\documentclass[11pt,a4paper]{article}
\usepackage[utf8]{inputenc}
\usepackage[T1]{fontenc}
\usepackage{newtxtext,newtxmath}
\usepackage[a4paper,margin=2.3cm]{geometry}
\usepackage{graphicx,booktabs,amsmath,xcolor}
\usepackage{placeins}
\usepackage[numbers,super,sort&compress]{natbib}
\usepackage[font=small,labelfont=bf,labelsep=period]{caption}
\usepackage[hidelinks]{hyperref}
\DeclareUnicodeCharacter{2212}{\ensuremath{-}}
\DeclareUnicodeCharacter{00B5}{\ensuremath{\mu}}
\hypersetup{pdftitle={Crystal-controlled fine structure of spin-orbit excitons in LiIrF6 and CsIrF6},pdfauthor={Yücel Yıldırım},pdfsubject={},pdfcreator={LaTeX},pdfproducer={pdfTeX}}
\begin{document}
\begin{center}
{\LARGE\bfseries Crystal-controlled fine structure of spin-orbit excitons in LiIrF$_6$ and CsIrF$_6$\par}
\vspace{1.0em}
{\large Y\"ucel Y\i ld\i r\i m\par}
\vspace{0.3em}
{\small Department of Mechanical Engineering, Faculty of Engineering and Natural Sciences, Istanbul Bilgi University, Ey\"upsultan 34060, Istanbul, T\"urkiye\\ Correspondence: \texttt{yucel.yildirim@bilgi.edu.tr}\par}
\end{center}

\begin{abstract}
\noindent In $d^4$ iridates and osmates the spin--orbit exciton is usually characterized by a single energy. In matched calculations for LiIrF$_6$ and CsIrF$_6$, the crystal changes the fine structure strongly while shifting the excitation barycentre comparatively little. Calculations on the same [IrF$_6$]$^-$ cage, isolated and embedded, in complete finite configuration spaces shift the first $J\approx1$ barycentre by 5.3~meV (1\%) but raise the splitting between the axial state A and the transverse pair E from 4.4 to 11.5~meV. In CsIrF$_6$ the crystal acts the other way, reducing the splitting from 22.2 to 8.1~meV. An independent correlated method reproduces both signs. Across six large-basis 2h0p boundary models, embedded LiIrF$_6$ keeps A below E by 11.3--12.0~meV. Preferential A and E selection in orthogonal resonant inelastic x-ray scattering geometries gives a simulated $\sim10$~meV orientation shift at 25~meV Gaussian resolution, providing a conditional test of their order.
\end{abstract}


\section*{Introduction}
A low-spin $d^4$ ion with strong spin--orbit coupling has a nonmagnetic $J=0$ ground state, yet it can respond strongly to a field through virtual transitions to the $J=1$ triplet above it. When intersite exchange becomes comparable to the singlet--triplet gap, the triplet can condense, and the magnet that results is excitonic\cite{Khaliullin2013,Meetei2015,ChaloupkaKhaliullin2019}. Ca$_2$RuO$_4$ shows the amplitude mode expected from this physics\cite{Jain2017}. In the 5$d$ series the Ir$^{5+}$ double perovskites have been the main test bed\cite{Cao2014,Dey2016,Terzic2017,Pajskr2016,Nag2016}, and resonant inelastic x-ray scattering (RIXS) has resolved their $J=1$ and $J=2$ excitations\cite{Kusch2018,Yuan2017}. In these studies the triplet is described mainly by its energy.

Below cubic symmetry the triplet splits into an axial state A and a transverse pair E. That splitting contributes to the single-ion anisotropy of the Van Vleck response and, together with transition matrix elements and intersite exchange, helps determine the low-energy modes and the polarization response. In $d^5$ iridates the analogous noncubic splitting of the $t_{2g}$ levels is known to depend on more than the shape of the IrO$_6$ octahedron: the anisotropic field of the surrounding cation lattice competes with the local distortion and can reverse its effect\cite{Hozoi2014,Bogdanov2015,Katukuri2014}. For the $d^4$ iridium(V) fluorides, separating the triplet's response to the cage from its response to the surrounding crystal requires a matched comparison. That separation matters for any effective model that takes its single-ion parameters from a free-cluster calculation.

The iridium(V) hexafluorides are well suited to the question. Their [IrF$_6$]$^-$ anions are nearly ideal octahedra placed in quite different alkali lattices, from rhombohedral LiIrF$_6$ (ref.~\citenum{Fitz2002}) to the larger heavy-alkali salts\cite{Mazej2007}. Their magnetism and optical spectra were studied decades ago\cite{Earnshaw1961,Allen1972,Gabuda2001}. Recent matrix-isolation spectroscopy and accompanying relativistic calculations support a nondegenerate spin--orbit ground state of the free anion; the calculations place its first $T_{1g}$ level near 0.56~eV (ref.~\citenum{Lu2024}). The tetravalent fluorides have been characterized by RIXS and dynamical mean-field theory\cite{Rossi2017,BirolHaule2015}, but they are $d^5$ systems with a different multiplet. Vibronic RIXS studies of iridium hexahalides further show why an observed peak need not coincide with a static level\cite{Iwahara2023}. The present work separates the fixed-nuclei $d^4$ fine structure from the molecular excitation scale.

We separate the two with a matched intervention. For each salt, we compare isolated and embedded calculations at the same fixed cage geometry, using measured coordinates for LiIrF$_6$ and PBE+SOC-relaxed internal coordinates within the measured cell for CsIrF$_6$. Each pair uses the same basis, orbital ensemble and complete finite configuration space. The barycentre of the first excited manifold changes by about 1\%, whereas the A--E splitting more than doubles in LiIrF$_6$ and falls by almost two-thirds in CsIrF$_6$. We then establish which computational choices change the Li fine structure and which do not, and show how polarized RIXS on an oriented crystal can test the predicted order.

\section*{Results}
\subsection*{The crystal changes fine structure at nearly fixed excitation energy}
\begin{figure}[htbp]
\centering
\includegraphics[width=\textwidth]{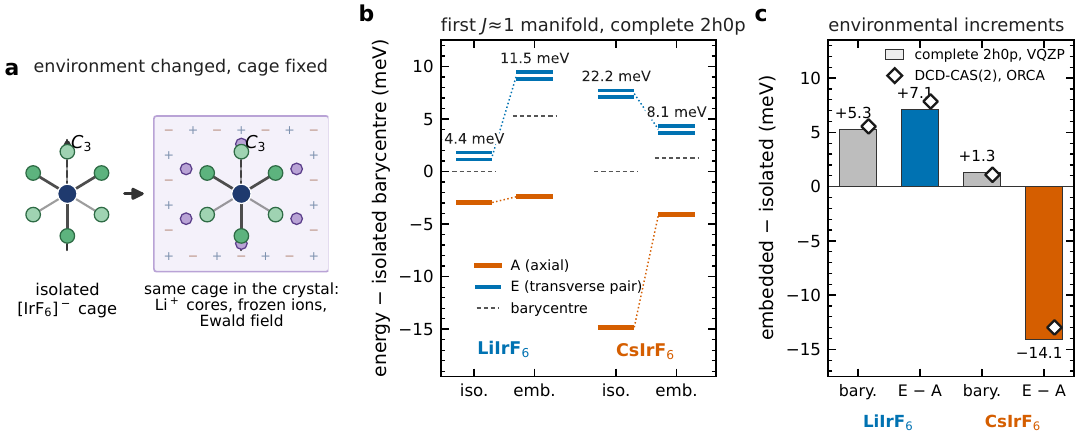}
\caption{\textbf{The crystal reshapes the first $J\approx1$ manifold at almost fixed barycentre.} \textbf{a}, The intervention, illustrated for LiIrF$_6$: the same fixed [IrF$_6$]$^-$ cage computed as an isolated anion and inside the crystal model (explicit Li$^+$ cores, frozen-ion potentials and an Ewald field). Li uses measured coordinates; Cs uses PBE+SOC-relaxed internal coordinates in the measured cell. \textbf{b}, Axial (A) and transverse (E) levels of the first excited manifold relative to each salt's isolated barycentre, complete 2h0p space, VQZP; dashed lines mark barycentres and numbers give E$-$A. \textbf{c}, Embedded-minus-isolated increments of barycentre and splitting; bars, complete 2h0p (OpenMolcas); diamonds, DCD-CAS(2) (ORCA) with its own basis and boundary.}
\label{fig:mech}
\end{figure}

The comparison that carries the argument changes one thing. We take the [IrF$_6$]$^-$ cage of LiIrF$_6$ at its measured geometry, compute it first as an isolated anion and then inside the crystal model, and keep the basis, the orbital ensemble, the configuration space and the spin--orbit treatment identical (Fig.~\ref{fig:mech}a). Orbitals are reoptimized in each environment, so the difference between the two calculations is the full response of the cage to its surroundings, orbital relaxation included.

We describe the three lowest excited states by their barycentre relative to the singlet ground state and their signed axial--transverse separation,
\begin{equation}
\Delta_1=\frac{E_A+E_{E,1}+E_{E,2}}{3}-E_0,\qquad
\delta_{TA}=\frac{E_{E,1}+E_{E,2}}{2}-E_A.
\label{eq:definitions}
\end{equation}
A positive $\delta_{TA}$ places A below E. The labels come from the threefold symmetry operation and transition matrix elements, rather than sorted energies. With excitation energies measured from $E_0$, $\Delta_A=\Delta_1-2\delta_{TA}/3$ and $\bar\Delta_E=\Delta_1+\delta_{TA}/3$.

In the complete 2h0p space at the VQZP level the crystal raises the first barycentre from 524.1 to 529.3~meV, a change of 1.0\%. Over the same step the separation between the transverse pair and the axial state grows from 4.4 to 11.5~meV (Fig.~\ref{fig:mech}b and Table~\ref{tab:pair}). Equation~(\ref{eq:definitions}) shows where the change goes: A moves by only +0.55~meV, while the E pair moves by +7.65~meV. The crystal thus acts almost entirely on the transverse components. In absolute terms the two increments are comparable, +5.3 and +7.1~meV, but they act on quantities that differ in size by two orders of magnitude, and the environment supplies 62\% of the embedded splitting.

\begin{figure}[htbp]
\centering
\includegraphics[width=\textwidth]{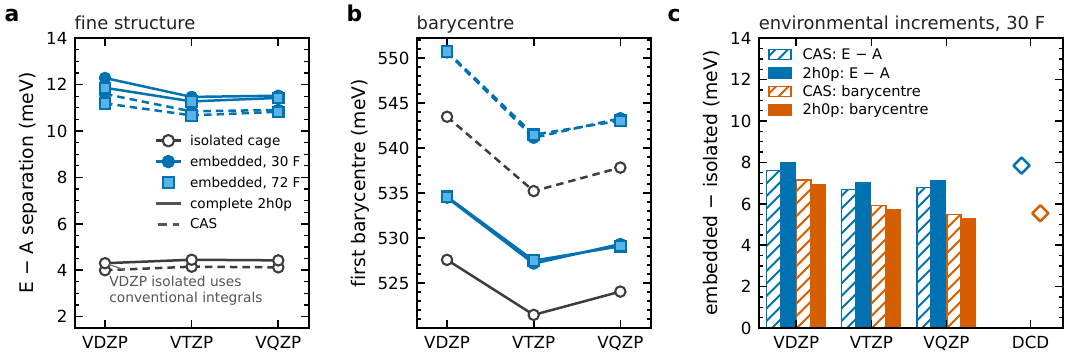}
\caption{\textbf{The LiIrF$_6$ increments are stable across basis, configuration space and boundary.} \textbf{a}, E$-$A separation and \textbf{b}, first barycentre of the isolated cage (open circles) and the embedded cluster with projector functions on 30 (filled circles) or 72 (squares) fluoride sites, in CAS (dashed) and complete 2h0p (solid). \textbf{c}, Embedded-minus-isolated increments: within each basis group, the bars from left to right are CAS splitting (blue hatched), 2h0p splitting (solid blue), CAS barycentre (orange hatched) and 2h0p barycentre (solid orange). Open diamonds at right show the independent DCD-CAS(2) splitting (blue) and barycentre (orange). The VDZP isolated cage uses conventional integrals; the VTZP and VQZP pairs share Cholesky-decomposed integrals. Lines connect calculations and are not uncertainty intervals.}
\label{fig:pair}
\end{figure}

The contrast holds at every level we tested (Fig.~\ref{fig:pair}). Measured relative to the isolated values, the splitting responds 132 to 168 times more strongly than the barycentre in the isolated/embedded series, whether the configuration space is CAS or 2h0p and whether occupied projector functions sit on 30 or 72 fluoride sites. From VTZP to VQZP the splitting increment changes by +0.080~meV and the barycentre increment by −0.418~meV. Extending the projector functions from 30 to 72 sites at VQZP moves them by −0.096 and −0.248~meV. The large relative sensitivity ratio reflects the small isolated splitting denominator; the absolute increments are the relevant energy changes. An independent calculation with a different code, a different correlation method and a different boundary, the ORCA DCD-CAS(2) pair, gives +5.54~meV for the barycentre and +7.85~meV for the splitting (Fig.~\ref{fig:mech}c).

\begin{table}[htbp]
\centering
\caption{\textbf{Matched isolated and embedded cages.} First barycentre $\Delta_1$ and signed splitting $\delta_{TA}=E(E)-E(A)$ (meV) at fixed cage geometry. Complete 2h0p, VQZP, OpenMolcas; DCD-CAS(2), triple-zeta, ORCA. The two codes use different boundaries and bases and are compared through their increments.}
\label{tab:pair}
\small
\begin{tabular}{llrrrrrr}
\toprule
 & & \multicolumn{2}{c}{isolated} & \multicolumn{2}{c}{embedded} & \multicolumn{2}{c}{increment}\\
\cmidrule(lr){3-4}\cmidrule(lr){5-6}\cmidrule(lr){7-8}
cage & method & $\Delta_1$ & $\delta_{TA}$ & $\Delta_1$ & $\delta_{TA}$ & $\Delta_1$ & $\delta_{TA}$\\
\midrule
LiIrF$_6$ & 2h0p & 524.1 & 4.42 & 529.3 & 11.52 & +5.28 & +7.10\\
 & DCD & 553.9 & 4.76 & 559.5 & 12.61 & +5.54 & +7.85\\
CsIrF$_6$ & 2h0p & 528.7 & 22.23 & 530.0 & 8.15 & +1.29 & −14.08\\
 & DCD & 558.7 & 23.61 & 559.8 & 10.63 & +1.09 & −12.98\\
\bottomrule
\end{tabular}
\end{table}

The isolated barycentres themselves sit close to the molecular scale reported for the free anion, whose first $T_{1g}$ level was computed near 0.56~eV by two-component and MRCI+SOC methods\cite{Lu2024}. The environmental comparison resolves how the crystal redistributes that molecular excitation scale.

\FloatBarrier

\subsection*{CsIrF$_6$ responds with the opposite sign}
\begin{figure}[htbp]
\centering
\includegraphics[width=\textwidth]{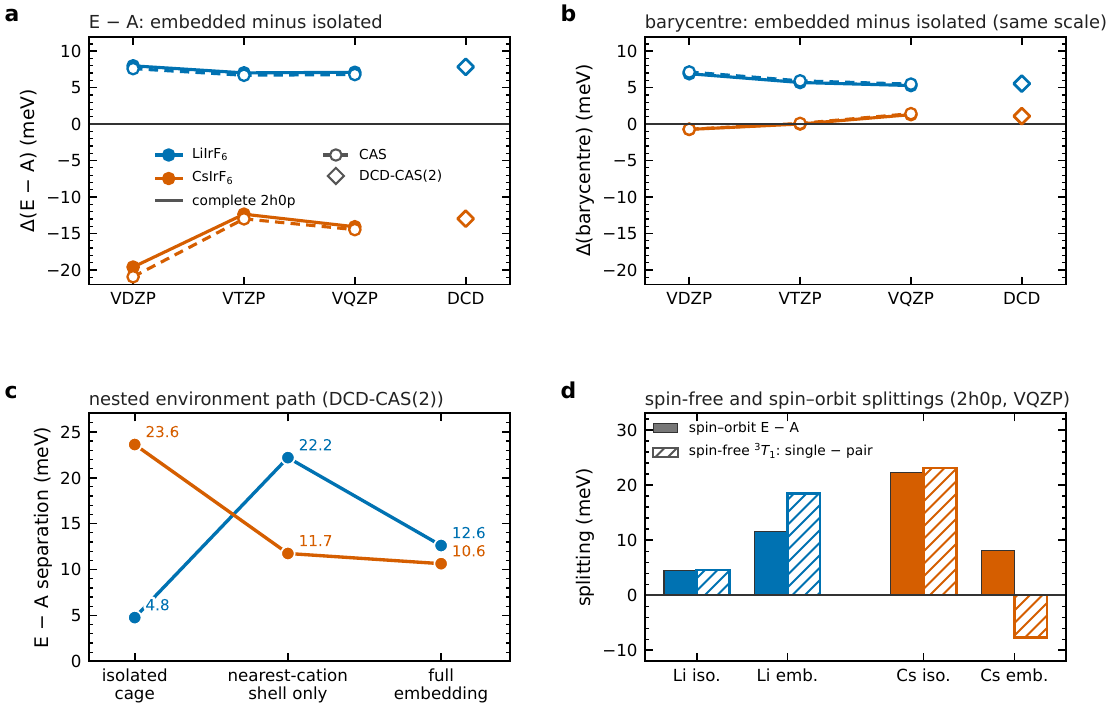}
\caption{\textbf{LiIrF$_6$ and CsIrF$_6$ respond with opposite signs.} \textbf{a}, Embedded-minus-isolated change of E$-$A and \textbf{b}, of the barycentre, on a common scale, for complete 2h0p (filled, solid) and CAS (open, dashed) through the basis sequence; diamonds give DCD-CAS(2). \textbf{c}, DCD-CAS(2) splitting along a nested path: isolated cage, nearest-cation shell without the outer field, full embedding. The intermediate fragments are charged model Hamiltonians, not a decomposition into electrostatic and Pauli terms. \textbf{d}, Spin--orbit E$-$A (filled) and spin-free single-minus-pair splitting of the lowest triplet (hatched), complete 2h0p, VQZP. The Cs spin-free splitting changes sign while the spin--orbit order does not.}
\label{fig:contrast}
\end{figure}

If the Li result reflected a generic tendency of embedding to enlarge trigonal splittings, the same intervention on another salt would push in the same direction. CsIrF$_6$ does the opposite (Fig.~\ref{fig:contrast}a). Its isolated cage is already strongly split, 22.2~meV at VQZP, and embedding reduces that to 8.1~meV while the barycentre moves by +1.3~meV. Here the axial level rises by +10.7~meV and the pair falls by 3.4~meV, so the crystal now acts mainly on A. The DCD-CAS(2) pair gives −13.0~meV, removing 55\% of the isolated splitting, with a barycentre change of +1.1~meV (Table~\ref{tab:pair}). The sign is negative at all three basis levels (−19.6, −12.4 and −14.1~meV). Its magnitude is less settled than in Li: the last basis step changes the Cs increment by −1.7~meV, so we do not quote it to better than about 2~meV.

The barycentre does not follow either sign. Plotted on the same scale (Fig.~\ref{fig:contrast}b), its increments stay within a few meV for both salts and at every basis level.

A nested path shows that the response is not carried by one shell of neighbours (Fig.~\ref{fig:contrast}c). Keeping only the nearest cation shell and removing the outer field takes the Li splitting from 4.8 to 22.2~meV; adding the rest of the crystal brings it back to 12.6~meV. In Cs both steps reduce the splitting, 23.6 to 11.7 to 10.6~meV. The intermediate fragments are charged model Hamiltonians, so this path is a reproducible sequence of interventions, not a measurement of separate electrostatic and Pauli contributions. A $2^3$ factorial analysis of the VDZP Li embedding assigns $+4.24$~meV to the measured trigonal geometry, $+9.91$~meV to the field and $-5.50$~meV to the short-range boundary under a Shapley allocation (Supplementary Note~3). These shares average over the specified switch orderings and distribute their interactions; they depend on the chosen counterfactual Hamiltonians.

The spin-free problem behaves differently again (Fig.~\ref{fig:contrast}d). Without spin--orbit coupling the lowest spin-triplet manifold separates into an orbital singleton and pair. In Cs that splitting changes sign on embedding, from +23.1 to −7.7~meV in 2h0p, while the spin--orbit E$-$A separation remains positive throughout. In Li the two quantities move together. No single proportionality connects the spin-free trigonal field to the spin--orbit fine structure across these environments, which is one reason the fine structure has to be computed in the full spin--orbit problem rather than inferred from a scalar crystal-field parameter.

\FloatBarrier

\subsection*{What fixes the Li order, and what does not}
\begin{figure}[htbp]
\centering
\includegraphics[width=\textwidth]{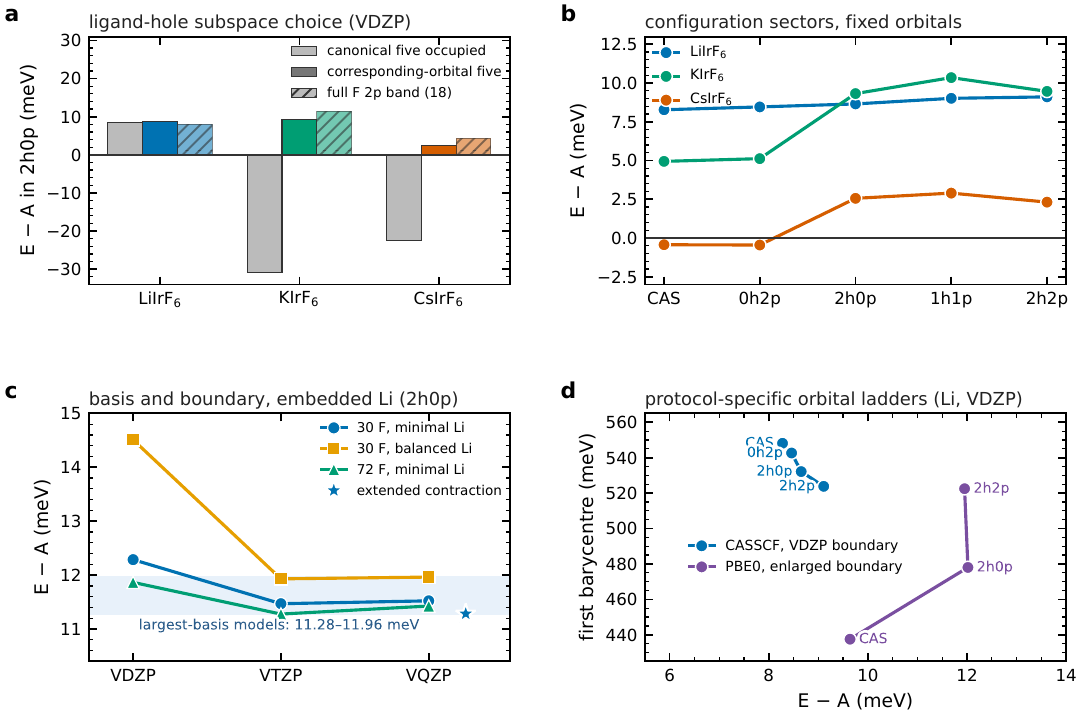}
\caption{\textbf{Which choices move the Li fine structure.} \textbf{a}, 2h0p splitting with three choices of the occupied ligand space (VDZP): five canonical orbitals selected by Ir~5$d$ population, five corresponding orbitals, and the full F~2p band. The negative K and Cs values come from the incomplete canonical subspace. \textbf{b}, Splitting across configuration sectors at fixed CASSCF orbitals. \textbf{c}, Embedded Li 2h0p splitting through the basis sequence for three boundary models and an extended contraction; the shaded band spans the six largest-basis models. \textbf{d}, Barycentre against splitting for the VDZP CASSCF sector series and the integer-hole PBE0 ladder. Their embeddings differ; the strictly matched reference-switch endpoints are listed separately in Supplementary Note~4. The barycentre moves by tens of meV, the splitting by a few.}
\label{fig:robust}
\end{figure}

A fine-structure prediction at the 10~meV scale is only useful if it survives the choices that enter every correlated calculation of a 5$d$ ion. We varied four of them separately (Fig.~\ref{fig:robust}).

The first is the choice of ligand orbitals for the hole sector. A common shortcut selects the five occupied canonical orbitals with the largest Ir~5$d$ population. In KIrF$_6$ and CsIrF$_6$ this misses part of a symmetry-compatible ligand combination: 37\% and 24\% of the bonding partner of the $a_{1g}$-like metal orbital lie outside the selected space, against 0.08\% in LiIrF$_6$. The resulting 2h0p splittings are strongly negative, −30.8 and −22.4~meV. With the corresponding-orbital selection they become +9.3 and +2.6~meV, and opening the full F~2p band gives +11.4 and +4.2~meV (Fig.~\ref{fig:robust}a). The sign reversal that a canonical subset seems to attribute to ligand holes therefore comes from the incomplete subspace. In LiIrF$_6$ the three selections agree to within 0.8~meV.

The second is the configuration space at fixed orbitals in the VDZP embedding. This sector series is distinct from the enlarged-boundary matched pairs. Moving from CAS through 0h2p, 2h0p and 1h1p to 2h2p changes the Li splitting by less than 1~meV, from 8.28 to 9.11~meV, while the barycentre falls by 24.3~meV over the same ladder (Fig.~\ref{fig:robust}b,d). KIrF$_6$ and CsIrF$_6$ keep positive splittings once holes are allowed.

The third is the basis and the boundary of the embedded Li model. With projector functions on 30 fluoride sites and a minimal Li basis, the 2h0p splitting is 12.29, 11.47 and 11.52~meV from VDZP to VQZP; the last step is +0.053~meV. A balanced Li basis changes the last step to +0.033~meV, 72 projector sites to +0.149~meV, and an extended contraction moves the VQZP value by −0.240~meV. The six largest-basis models span 11.28--11.96~meV (Fig.~\ref{fig:robust}c). The barycentre is more sensitive to the same changes: +2.7~meV for the balanced basis step and +6.1~meV for the extended contraction. We read the 11.3--12.0~meV interval as the spread of these tested 2h0p models. It is not a confidence interval and does not include correlation beyond 2h0p, structural uncertainty or vibronic effects.

The fourth is the orbital reference itself. Replacing CASSCF orbitals by orbitals from an integer-hole PBE0 density, at the same basis, geometry and embedding, reverses the sign of the hole-sector correction to the barycentre: CAS to 2h0p is −16.1~meV on CASSCF orbitals and +40.5~meV on PBE0 orbitals. The two references agree on the ten-orbital union of metal and selected ligand orbitals to within 2.4$^\circ$ but divide it differently, by up to 8.1$^\circ$, so ``CAS'' denotes a different many-electron space in each. The splitting barely notices: 9.64, 12.02 and 11.95~meV along the PBE0 ladder. Figure~\ref{fig:robust}d places the VDZP CASSCF sector series and the PBE0 ladder in one plane; the quoted $-16.1$ and $+40.5$~meV shifts instead use the matched enlarged-boundary orbital comparison in Supplementary Note~4. They travel tens of meV in barycentre and a few meV in splitting, always with A below E.

The absolute energy is the quantity these checks do not settle. On the recovered Li reference, DCD-CAS(2) raises the CASSCF barycentre from 545.3 to 559.5~meV, and averaging the orbitals over the lowest three triplets instead of the full ensemble adds a further +10.9~meV. Before that separate orbital-ensemble variation, the main orbital-reference and correlation series spans first barycentres between 438 and 559~meV. Transferring each protocol's own error from measured $d^4$ references (K$_2$OsCl$_6$, K$_2$OsBr$_6$, Ba$_2$YIrO$_6$)\cite{Warzanowski2023,Kusch2018,Yuan2017} gives 415--500~meV, a scenario rather than an error bar, because the transfer between oxidation states and ligands is untested and a RIXS maximum is not a static barycentre. Multistate perturbation theory gives centroids in the same range but splits the nominal E pair by several meV in this system; the companion manuscript by Y. Y\i ld\i r\i m, \textit{Symmetry and observable-consistency tests for correlated spin--orbit multiplet calculations}, analyses that defect, and the primary fine-structure estimate here comes from complete variational spaces, with DCD-CAS(2) providing an independent check of the environmental increments.

\FloatBarrier

\subsection*{Two orthogonal channels and a scattering test}
The order of A and E becomes measurable because the two states couple to orthogonal operators. In the representative Li VDZP complete-2h0p response model the magnetic dipole strength from the ground state to A is 5.05~$\mu_\mathrm B^2$, entirely along the threefold axis, and the summed strength to the E pair is 9.93~$\mu_\mathrm B^2$, entirely transverse; the forbidden components are at most $\ensuremath{2.3\times10^{−9}}$ of the allowed ones. The local susceptibility of that model inherits the same anisotropy, $\chi_\parallel=651.1$ and $\chi_\perp=630.5$ in units of $10^{-6}$~cm$^3$~mol$^{-1}$ at 1~K. Part of each value comes from states above the first manifold, which carry negligible thermal weight but enter through the Van Vleck sum, so the response is not fixed by the lowest gap alone. Because the fine structure sits 532~meV above the ground state, it leaves no low-temperature Schottky signature; the electronic heat capacity of the same model is \ensuremath{1.2\times10^{−5}}~J~mol$^{-1}$~K$^{-1}$ at 300~K. These values are single-ion predictions; no LiIrF$_6$ susceptibility measurement is used to calibrate them.

\begin{figure}[htbp]
\centering
\includegraphics[width=\textwidth]{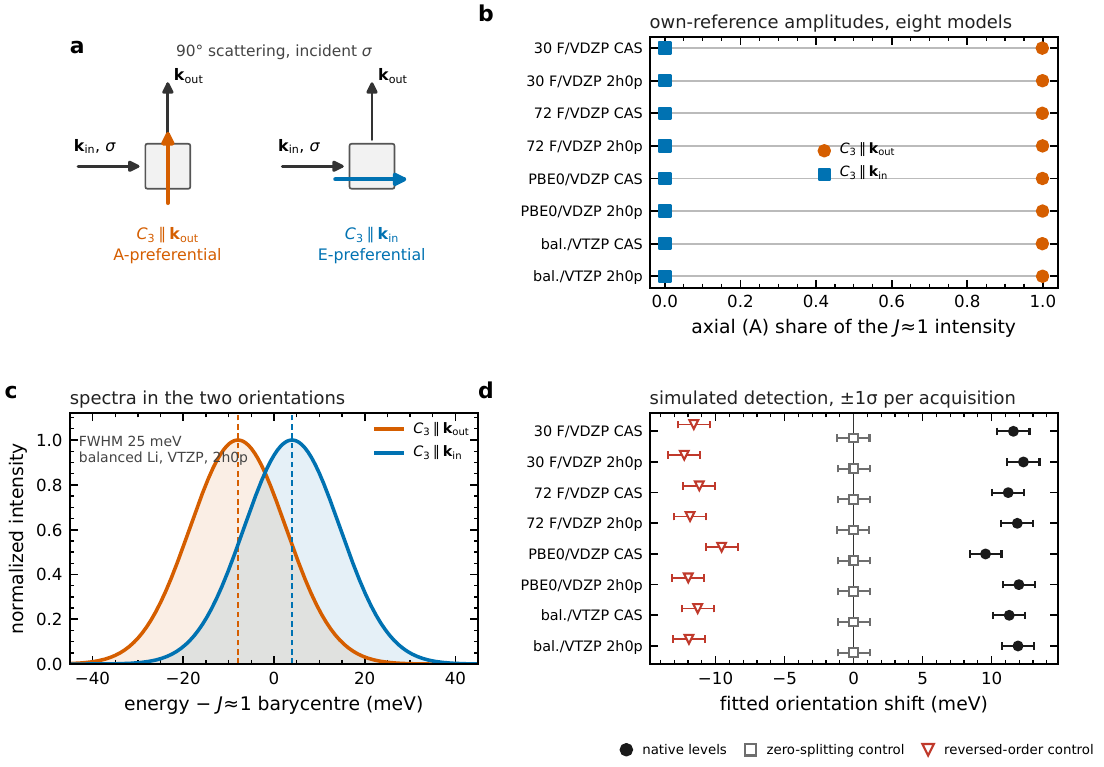}
\caption{\textbf{A polarized scattering test of the predicted order.} \textbf{a}, Two sample orientations at $90^\circ$ scattering with $\sigma$ incident light: $C_3\parallel\mathbf k_\mathrm{out}$ selects A and $C_3\parallel\mathbf k_\mathrm{in}$ selects E. \textbf{b}, Axial share of the $J\approx1$ intensity in each orientation for eight own-reference electronic models (four references, CAS and 2h0p). \textbf{c}, Fixed-nuclei spectra of the balanced-Li VTZP 2h0p model at 25~meV FWHM; dashed lines mark intensity-weighted centres. \textbf{d}, Orientation shifts recovered from simulated measurements (Methods): native levels (filled), zero-splitting control (squares) and reversed-order control (triangles). Bars are $\pm1\sigma$ of a single acquisition, combining the fitted-centre spread of 2000 Poisson realizations per geometry with a 1~meV calibration term; they are not electronic-structure error bars.}
\label{fig:rixs}
\end{figure}

Resonant inelastic x-ray scattering at the Ir $L_3$ edge reaches the $J\approx1$ manifold directly\cite{Ament2011,Kim2017}. With $90^\circ$ scattering and $\sigma$ incident light, placing $C_3$ along the outgoing beam selects the axial state, and placing it along the incoming beam selects the pair (Fig.~\ref{fig:rixs}a). Each of the eight models we evaluated with its own dipole integrals and eigenvectors (four orbital and boundary references, each in CAS and 2h0p) gives an A share close to one in the first geometry and close to zero in the second, with a contrast of 0.9984--0.9991 (Fig.~\ref{fig:rixs}b). A full intermediate-state atomic calculation softens this to an A fraction of 0.921--0.9995 across the tested core-hole parameters, so the geometries are preferential rather than exact extinctions.

For an A-preferential geometry $(A)$ and an E-preferential geometry $(E)$, the first-moment displacement is
\begin{equation}
\overline E^{(E)}-\overline E^{(A)}=
\left[f_A^{(A)}-f_A^{(E)}\right]\delta_{TA},
\label{eq:centroid}
\end{equation}
where $f_A^{(g)}$ is the fraction of first-manifold intensity carried by A. This relation assumes a negligible E-pair defect. Convolution with a normalized instrumental kernel of zero first moment preserves the full, background-subtracted line centroid. It does not fix the peak maximum or a Gaussian centre fitted over a finite window; those estimators require an explicit line-shape calculation.

The calculated splitting is smaller than the 25~meV resolution used in our line-shape test, but the simulated orientation dependence survives this broadening. At 25~meV resolution the two orientations give visibly displaced lines (Fig.~\ref{fig:rixs}c). We simulated the measurement with the counting, background and calibration assumptions given in Methods. Fitting each orientation with a single Gaussian recovers shifts of 9.6--12.3~meV between the two geometries, 8.3--10.6 standard deviations of a single acquisition (Fig.~\ref{fig:rixs}d). Spectra built with zero splitting give no shift, and spectra with the order reversed give the opposite sign; none of the 96,000 fits failed. The simulation assumes fixed nuclei and a known orientation. Vibronic structure, polarization leakage, alignment, self-absorption and sample-dependent backgrounds can change the contrast or bias a fitted shift. Vibronic RIXS in cubic iridium hexahalides illustrates why a fitted peak need not track a static level\cite{Iwahara2023}. An oriented crystal in which the line moves to lower energy when $C_3$ points along the incoming beam would contradict the predicted static order if those effects and any momentum-dependent intersite shift were controlled; a powder averages the two geometries.

\FloatBarrier

\subsection*{Periodic context}
Nonmagnetic PBE+SOC gives a Kohn--Sham gap of 0.42~eV at the measured structure. The $G_0W_0$@PBE calculation has multiple Dyson solutions associated with a strong screening pole\cite{Veril2018,Monino2022}. Frequency-grid and spectral-transport controls characterize that fixed reference, but do not select a unique physical branch or close screening-rank convergence. We therefore adopt no quasiparticle gap. A broken-symmetry PBE+SOC solution lies 34.3~meV per formula unit below the matched nonmagnetic state, so the cluster singlet does not establish the bulk magnetic ground state. Supplementary Note~8 gives these periodic diagnostics; neither calculation supplies an energy correction to the neutral cluster excitations.

Core-augmented Bader and critic2 partitions of the nonmagnetic PBE+SOC reference give rounded charges of $+2.20e$ on Ir, $+0.92e$ on Li and $-0.52e$ per F on the $216^3$ integration grid, or about $-0.92e$ for the IrF$_6$ unit (Supplementary Note~8). These density partitions describe the chosen reference and retain the formal Ir(V) electron count used for the correlated cluster.

\section*{Discussion}
The environmental comparison separates two responses. In LiIrF$_6$, a 1\% barycentre shift accompanies a more than twofold increase in fine structure; in CsIrF$_6$, the crystal suppresses that fine structure. In a spin-one basis with dimensionless $J_z$, the axial state and an ideal degenerate transverse pair are represented by
\begin{equation}
H_{J\approx1}=\Delta_1 I_3+\delta_{TA}\left(J_z^2-\tfrac23 I_3\right).
\label{eq:heff}
\end{equation}
Here $I_3$ is the identity operator and the energies are measured from the ground state. The second term is traceless. For a perturbation restricted to a fixed three-state manifold, its traceless part redistributes levels without changing their mean at first order. This algebra does not require the full environmental perturbation to be traceless: scalar shifts, the ground-state reference, orbital relaxation and mixing with other multiplets can move the barycentre. The small barycentre change is a numerical result of the matched calculations, not a symmetry protection theorem. The parametrization reproduces the axial level and the E-pair mean; small numerical E-pair defects are checked separately.

Longer-range fields already play an important role in $d^5$ iridates\cite{Hozoi2014,Bogdanov2015}. The present comparison establishes their effect on a $d^4$ spin--orbit exciton and shows opposite increments in two alkali fluoride environments. An effective single-ion model that imports the free-cage splitting would underestimate the Li value and overestimate the Cs value. The ligand-space control gives a related practical warning: ranking occupied canonical orbitals by metal population can omit part of a symmetry-compatible bonding combination and reverse the inferred order.

The absolute Li excitation energy remains protocol dependent by about 0.1~eV. The Cs environmental increment retains its sign but changes by about 1.7~meV at the last basis step. The 11.3--12.0~meV Li interval describes six large-basis 2h0p boundary models; it is not a total uncertainty estimate. Vibrational structure can distinguish a fitted scattering peak from a static eigenvalue\cite{Iwahara2023,Warzanowski2023}. The separate cage-vibronic model reduces the effective splitting without reversing it, but cannot supply a correction without matched crystalline potentials. 

A separate two-site Wannier--Kanamori projection gives ambient branch widths of 1.49--1.98~meV for its imposed 514/11~meV local barycentre/splitting, below the 11.5~meV fine structure discussed here. Positive all-wavevector quadratic-Hessian bounds are 499.2~meV for that matching and 335.0~meV when the local spectrum is taken from the same Wannier Hamiltonian as the exchange (Supplementary Note~9). These controls exclude continuous harmonic softening within the specified models.

\section*{Conclusions}
At fixed cage geometry, the crystal strongly modifies the axial--transverse separation while leaving the molecular excitation scale nearly unchanged. Complete finite-space calculations and independent DCD-CAS(2) comparisons agree on the opposite environmental responses of LiIrF$_6$ and CsIrF$_6$. For LiIrF$_6$, A remains below E in the tested electronic models. Polarized $L_3$-edge RIXS offers a direct differential test: under the stated fixed-nuclei conditions, placing $C_3$ along the outgoing beam gives a lower line centre than placing it along the incoming beam, with simulated shifts near 10~meV at 25~meV Gaussian FWHM. Testing that sign requires control of experimental and vibronic contributions to the line shape.

\section*{Methods}
\subsection*{Structures and embedding}
The LiIrF$_6$ cage is taken from the single-crystal refinement of Fitz and co-workers\cite{Fitz2002}. The CsIrF$_6$ cage uses internally relaxed PBE+SOC coordinates in the measured rhombohedral cell; the Li and Cs geometries therefore have different origins, and comparisons between the two salts are made only through their own matched isolated/embedded pairs. For the threefold axis $\hat{\mathbf c}$ we define the acute Ir--F angle $\theta_i=\arccos(|\mathbf r_i\cdot\hat{\mathbf c}|/|\mathbf r_i|)$ and $\delta_\theta=\langle\theta_i\rangle-\arccos(1/\sqrt3)$. The measured Li cage has $\delta_\theta=−0.138^\circ$, a weak axial elongation; this geometric sign does not by itself fix the sign of the electronic trigonal splitting.

In the cluster frame, Ir is at the origin and $C_3$ is along $z$. The following F positions in \AA{} and their inversion partners specify the cages:
\begin{center}
\begin{tabular}{lrrr}
\toprule
cage & $x$ & $y$ & $z$\\\midrule
Li & 0.89157970 & 1.24093212 & 1.08599220\\
Li & -1.52046859 & 0.15166461 & 1.08599220\\
Li & 0.62888889 & -1.39259673 & 1.08599220\\
Cs & 1.50098541 & -0.35404088 & -1.11998678\\
Cs & 1.05710110 & 1.12287105 & 1.11998678\\
Cs & 0.44388431 & -1.47691193 & 1.11998678\\\bottomrule
\end{tabular}
\end{center}
The measured Cs cell has $a_r=5.27$~\AA{} and $\alpha_r=96.2^\circ$\cite{Mazej2007}; its internal coordinates are from a fixed-cell PBE+SOC relaxation. Coordinate digits identify the computational input, not structural uncertainty.

The central [IrF$_6$]$^-$ unit is all-electron. In the OpenMolcas models\cite{FdezGalvan2019,LiManni2023} the six nearest Li$^+$ ions within 2.3~\AA{} of the cage fluorides are explicit closed-shell cores, ions within 7~\AA{} are represented by frozen-ion \textit{ab initio} model potentials\cite{Huzinaga1987,BarandiaranSeijo1988}, and a fitted point-charge array reproduces the formal-charge Ewald potential with the explicit sites removed. The embedded Li reference therefore holds 144 explicit electrons: 132 on the anion and twelve in the Li cores. Occupied projector functions on 30 selected (or all 72) surrounding F sites enlarge the variational space for orthogonality to the environment; they add no electrons and make the environment no more polarizable. The ORCA comparisons\cite{Neese2012,Neese2022,Neese2025} use total-ion boundary potentials without cation basis functions. Because orbitals are reoptimized in each environment, every isolated-to-embedded increment reported here is a total response that includes orbital relaxation.

In atomic units the one-electron boundary operator is
\begin{equation}
V_{\rm emb}(\mathbf r)=-\sum_A\frac{Q_A}{|\mathbf r-\mathbf R_A|}
+\sum_B\left[V_{B,\rm loc}(r_B)+\sum_{\ell m}|\ell m;B\rangle\Delta V_{B\ell}(r_B)\langle\ell m;B|\right].
\label{eq:embedding}
\end{equation}
Ionic Coulomb tails already present in a boundary potential are excluded from the explicit charge sum. The VQZP field contains 5104 charges. The 144-electron CAS reference has 70 inactive orbitals and four active electrons; the ligand-active extension has 65 inactive orbitals and fourteen active electrons. The input charge parameter $-59$, combined with effective nuclear charges summing to 85, gives that electron count and is not the charge of the central anion.

\subsection*{Electronic Hamiltonian, configuration spaces and spin--orbit coupling}
Scalar relativity enters through the second-order Douglas--Kroll--Hess Hamiltonian\cite{Hess1986} with ANO-RCC basis sets of double-, triple- and quadruple-zeta quality\cite{Roos2004,Roos2005} (VDZP, VTZP, VQZP). The VTZP and VQZP isolated/embedded pairs share Cholesky-decomposed integrals with threshold $10^{-6}$; the VDZP isolated cage was computed with conventional integrals and is marked wherever it appears. The main OpenMolcas 24.02 orbitals use CASSCF(4,5) \cite{Roos1980} with an equal state average over all 45 triplet roots. The scalar shell contains 50 singlets, 45 triplets and five quintets, spanning 210 spin components; retaining those sectors in the subsequent finite-space Hamiltonian does not imply that they all entered the orbital average.

Configuration-interaction spaces are built at fixed orbitals from three groups of five orbitals: occupied ligand combinations, the metal shell, and correlating partners. The labels 2h0p, 0h2p, 1h1p and 2h2p allow up to two holes, two particles, one of each, or both. The occupied group is selected by corresponding-orbital projection\cite{AmosHall1961}: within the 18 occupied F~2p orbitals, written in a L\"owdin-orthogonalized\cite{Lowdin1950} atomic basis, we diagonalize the projected Ir~5$d$ weight and keep the five leading eigenvectors. At Li/VQZP the fifth and sixth eigenvalues are separated by 0.227, and the selected space lies within $0.23^\circ$ of an AVAS selection\cite{Sayfutyarova2017}. The complete CAS, 2h0p and 2h2p determinant spaces hold 210, 12\,180 and 629\,055 determinants; all spin sectors are kept. Spin--orbit coupling is added through atomic mean-field integrals\cite{Hess1996} in a state-interaction step\cite{Malmqvist1989,Malmqvist2002}, and the lowest spin--orbit eigenstates of the complete finite spaces are found with a determinant-based solver\cite{Olsen1988}. Reported eigenpair residuals are below $10^{-10}$ Hartree for 2h0p.

Explicitly, write the occupied AO coefficients as $C_{\rm occ}$, their L\"owdin representation as $B=S^{1/2}C_{\rm occ}$, and the orthogonal Ir-d projector in that representation as $Q_d$. The selector diagonalizes
\begin{equation}
M=B^\dagger Q_dB,\qquad MU=U\Lambda,
\label{eq:selector}
\end{equation}
and retains the five leading eigenvectors. A unitary rotation of the parent occupied orbitals preserves the selected subspace when the fifth/sixth eigenvalue boundary is separated. The AVAS comparison uses a different atomic-natural-orbital projector and is not the implemented selector.

\subsection*{Independent correlated treatment}
The ORCA comparisons use the dynamic-correlation-dressed CAS method DCD-CAS(2) \cite{Pathak2017,Lang2019} with its order-1 bias correction, together with strongly contracted and quasi-degenerate NEVPT2\cite{Angeli2001,Angeli2002,Angeli2004}. The ORCA 6.1.1 CASSCF(4,5) ensemble includes all five quintets, 45 triplets and 50 singlets, with equal total weight in the three spin blocks and equal root weights within each block. This differs from the OpenMolcas 45-triplet orbital average. The basis is SARC-DKH-TZVP on Ir and DKH-def2-TZVP on F. Matched ORCA pairs use RIJK, Newton--Raphson orbital steps, an energy tolerance of $10^{-12}$ Hartree and an orbital-gradient threshold of $2.5\times10^{-4}$. Spin--orbit coupling is treated by quasi-degenerate state interaction over all 210 components.

\subsection*{Observables and symmetry assignment}
The barycentre is $\Delta_1=(E_A+E_{E,1}+E_{E,2})/3-E_0$ and the signed separation is $\delta_{TA}=(E_{E,1}+E_{E,2})/2-E_A$, evaluated relative to the same ground state. The exact component relations are $\Delta_A=\Delta_1-2\delta_{TA}/3$ and $\bar\Delta_E=\Delta_1+\delta_{TA}/3$.
States are assigned from wavefunctions, never from sorted energies. A numerical threefold operation is built from the one- and two-electron tensors, checked for closure and covariance, and resolved inside each low-energy eigenspace after the large scalar core energy is removed; residual leakage between subspaces is below $10^{-12}$. The trivial character labels A and the complex-conjugate pair labels E. In this even-electron, nonmagnetic Hamiltonian the pairing of conjugate characters follows from time reversal; it is not Kramers degeneracy. The axial spin-transition strength provides an independent assignment.

\subsection*{Magnetic response}
The supplementary response controls distinguish a 132-electron CASSCF-derived model with coreless Li boundary potentials from a 144-electron integer-hole PBE0-derived model with explicit Li cores. CAS and 2h0p retain the same orbitals and boundary within each family; comparisons between these two response families combine orbital and boundary changes (Supplementary Note~6).
Magnetic dipole matrix elements use $\boldsymbol\mu=-\mu_\mathrm B(\mathbf L+g_e\mathbf S)$. For this zero-field, time-reversal-invariant Hamiltonian the mean moment vanishes. The connected Kubo response therefore reduces to the sum\cite{Kubo1957}
\begin{equation}
\chi_{\alpha\alpha}(T)=\frac{N_A}{Z}\sum_{nm}\frac{e^{-\beta E_n}-e^{-\beta E_m}}{E_m-E_n}\,|\langle n|\mu_\alpha|m\rangle|^2 ,
\label{eq:kubo}
\end{equation}
with the analytic limit for degenerate levels, evaluated in Gaussian units and quoted in $10^{-6}$~cm$^3$~mol$^{-1}$. A Sternheimer solve adds every higher eigenstate of the determinant space; thermal truncation is bounded separately. These are single-ion electronic responses without intersite exchange.

\subsection*{Scattering calculation}
For Ir $L_3$-edge RIXS we evaluate the fast-collision operator $D^\dagger_{\epsilon'}P_{2p_{3/2}}D_\epsilon$ with each model's own dipole integrals and eigenvectors\cite{Ament2011,Kim2017}, summing both outgoing polarizations through $I-\hat{\mathbf k}_\mathrm{out}\hat{\mathbf k}_\mathrm{out}^{\mathsf T}$. The scattering angle is $90^\circ$ with $\sigma$ incident polarization. The two sample orientations place $C_3$ along $\mathbf k_\mathrm{out}$ or along $\mathbf k_\mathrm{in}$. Synthetic spectra keep the three calculated sublevels, convolve them with a 25~meV Gaussian, and add 1000 Poisson counts per orientation, a flat background of 10\% of the peak and a 1~meV calibration uncertainty on the orientation difference. Each geometry is simulated 2000 times and fitted with one Gaussian plus a constant; zero-splitting and reversed-order spectra are processed identically. Error bars are $\pm1\sigma$ of a single acquisition, $\sqrt{s_A^2+s_E^2+(1~\mathrm{meV})^2}$, with $s_A$ and $s_E$ the sample standard deviations of the fitted centres. Core-hole multiplets and vibronic broadening are outside this approximation.

The atomic intermediate-state control retains 210 final and 1008 core-hole states and evaluates
\begin{equation}
I(\Omega)\propto\sum_f\left|\sum_\nu
\frac{\langle f|D_{\epsilon'}^\dagger|\nu\rangle\langle\nu|D_\epsilon|0\rangle}
{E_0+\hbar\omega_{\rm in}-E_\nu+i\Gamma_\nu}\right|^2
\delta(\hbar\Omega-E_f+E_0).
\label{eq:kh}
\end{equation}
Here $\Gamma_\nu$ is a half-width. The nominal core--valence Slater integrals $(F^2_{pd},G^1_{pd},G^3_{pd})=(0.7,0.5,0.3)$~eV are multiplied together by 0, 0.5, 1 or 2; intermediate-state FWHM values are 3, 5.25 and 7~eV; detunings are $-4,-2,0,+2$~eV from the model absorption centroid. The nominal calculation uses scale 1, 5.25~eV FWHM and zero detuning. Only the A-preferential geometry received the full scan. CAS amplitudes are combined with separately correlated energies, so this is an atomic sensitivity calculation, not a second fully correlated crystal spectrum.

\subsection*{Vibronic sensitivity model}
A separate $T_1\otimes(e_g+t_{2g})$ cage model uses
\begin{equation}
H_{\rm vib}=H_{\rm trig}+\sum_j\hbar\omega_j a_j^\dagger a_j
+g_e(q_\theta T_\theta+q_\epsilon T_\epsilon)+g_t\sum_{j=1}^{3}q_jT_j.
\label{eq:vib}
\end{equation}
The common zero-point constant is omitted, $q_j=a_j+a_j^\dagger$, and $H_{\rm trig}=-(\delta/3)(\mathbf u\mathbf u^T-I_3)$ for $\mathbf u=(1,1,1)^T$. The matrices are $T_\theta=\operatorname{diag}(-1/2,-1/2,1)$, $T_\epsilon=\operatorname{diag}(\sqrt3/2,-\sqrt3/2,0)$, and $T_j$ with negative unit entries in one symmetric off-diagonal $yz$, $zx$ or $xy$ pair. The singlet initial state is a harmonic vacuum without linear coupling. Total phonon occupation is truncated at six and checked against eight. The strongest A/E transitions below the first phonon threshold define the separation. With static input $(\Delta_1,\delta)=(532.146,8.653)$~meV, two independently differentiated cage models have $(\hbar\omega_e,\hbar\omega_t,g_e,g_t)$ equal to $(75.1474,32.5344,29.5121,12.2445)$ and $(76.0404,31.9509,29.0794,13.3197)$~meV. Their initial vibrational potentials are not matched to the final embedded references; their reduction factors are not applied to the large-basis static splitting.

\subsection*{Periodic reference}
Periodic calculations use Quantum ESPRESSO\cite{Giannozzi2009,Giannozzi2017} with PBE\cite{PBE1996}, spin--orbit coupling and norm-conserving pseudopotentials\cite{vanSetten2018} at 100/400~Ry wavefunction/density cutoffs on the measured structure. Many-body perturbation calculations use WEST\cite{Govoni2015} in the $G_0W_0$@PBE approximation\cite{Hedin1965,Hybertsen1986}. Charge partitions use the Bader construction, evaluated with the Henkelman implementation and critic2\cite{Henkelman2006,OteroDeLaRoza2014}.

\section*{Data availability}
Calculation inputs and outputs, native finite-space Hamiltonians, numerical source tables, source mappings and file hashes have been uploaded to a private Zenodo draft under reserved DOI \href{https://doi.org/10.5281/zenodo.23911978}{10.5281/zenodo.23911978}. Public access begins when the deposit is published.

\section*{Code availability}
Analysis, replay and plotting scripts have been uploaded with the data to the private Zenodo draft under reserved DOI \href{https://doi.org/10.5281/zenodo.23911978}{10.5281/zenodo.23911978}. Public access begins when the deposit is published. OpenMolcas, ORCA, Quantum ESPRESSO and WEST are obtained from their developers under their respective licences.

\section*{Acknowledgments}
The principal electronic-structure calculations reported in this paper were fully performed using the EuroHPC Joint Undertaking (EuroHPC JU) supercomputer MareNostrum 5, hosted by the Barcelona Supercomputing Center (BSC). Access to MareNostrum 5 was provided through a national access call coordinated by the Scientific and Technological Research Council of Turkey (T\"UB\.{I}TAK). We gratefully acknowledge BSC, T\"UB\.{I}TAK, and the EuroHPC JU for providing access to these resources and supporting this research.

\section*{Competing interests}
The author declares no competing interests.

\section*{Tool Use}
OpenMolcas was used for multiconfigurational, finite-configuration-space and spin--orbit calculations, and ORCA for independent DCD-CAS(2) and NEVPT2 calculations. Quantum ESPRESSO was used for periodic density-functional calculations, WEST for $GW$ calculations, and the Henkelman implementation and critic2 for charge-density partitioning. Analysis and plotting scripts were used to process calculation outputs and prepare figures. Computational details and software references are provided in Methods and the Supplementary Information.

During the preparation of this manuscript, the author used generative artificial intelligence assistants for language editing and text organization. No text, data, figures, or scientific interpretations were generated autonomously. Numerical results were obtained using the computational methods described in this work. The author performed all calculations, verified every number, figure, and reference against primary sources, and takes full responsibility for the content of the published article.

\bibliographystyle{naturemag}
\bibliography{references}

\end{document}


\begin{center}
{\Large\bfseries Supplementary Information\par}\vspace{0.4em}
{\large for\par}\vspace{0.3em}
{\large\itshape Crystal-controlled fine structure of spin-orbit excitons in LiIrF$_6$ and CsIrF$_6$\par}\vspace{0.8em}
{\normalsize Y\"ucel Y\i ld\i r\i m\par}
{\small Department of Mechanical Engineering, Istanbul Bilgi University, Istanbul, T\"urkiye\par}
\end{center}
\vspace{0.5em}
\noindent\textbf{Contents.} Note~1, structures, embedding and electron count. Note~2, finite-space Hamiltonians and numerical checks. Note~3, matched environment tables and factorial analysis. Note~4, correlation and orbital-reference controls. Note~5, basis and boundary series. Note~6, symmetry, magnetic response and electronic thermodynamics. Note~7, scattering calculation and simulated detection. Note~8, periodic reference, $GW$ controls and charge partitions. Note~9, conditional intersite-exciton model.

\section*{Supplementary Note 1. Structures, embedding and electron count}
\textbf{Cages.} The LiIrF$_6$ cage uses the single-crystal coordinates of ref.~\citenum{Fitz2002}. With the threefold axis $\hat{\mathbf c}$, the mean acute Ir--F angle is $54.5978^\circ$, so $\delta_\theta=\langle\theta_i\rangle-\arccos(1/\sqrt3)=−0.1378^\circ$, and the axial-to-transverse ratio at fixed bond length is $\sqrt2\cot\theta=1.00511$: a weak axial elongation. The CsIrF$_6$ cage uses PBE+SOC internal coordinates relaxed in the measured rhombohedral cell at 100/400~Ry. Because the two salts have structures of different origin, we compare them only through their own matched isolated/embedded pairs, never through absolute splittings.

\textbf{Embedding.} Supplementary Table~\ref{tab:emb} summarizes the two boundary models. In OpenMolcas the explicit region contains the all-electron [IrF$_6$]$^-$ anion and the six Li$^+$ ions within 2.3~\AA{} of a cage fluoride, treated as closed-shell cores in the inactive space. Ions within 7~\AA{} carry frozen-ion \textit{ab initio} model potentials\cite{Huzinaga1987,BarandiaranSeijo1988}. A finite array of 5104 point charges, fitted with a common gauge, reproduces the formal-charge Ewald potential once the explicit and model-potential sites are removed. Projector functions on 30 or 72 frozen fluoride sites add variational freedom for orthogonality without adding electrons. The native input lists effective frozen-ion charges, so the formal ``total charge'' of the deck is not the net charge of the anion; we therefore report electron counts directly.

\begin{table}[h]
\centering
\caption{\textbf{Boundary models.} Explicit electrons, embedding components and the comparisons in which each model is used.}
\label{tab:emb}
\small
\begin{tabular}{p{3.0cm}p{5.4cm}p{6.0cm}}
\toprule
model & composition & used for\\
\midrule
isolated cage & all-electron [IrF$_6$]$^-$, 132 electrons & matched isolated member, OpenMolcas and ORCA\\
OpenMolcas embedded & anion + 6 Li$^+$ cores (144 electrons), AIMPs to 7~\AA, projector functions on 30 or 72 F, 5104 point charges & complete-space pairs, basis and boundary series, own-reference scattering amplitudes\\
response family A & anion, 132 electrons, coreless Li boundary potentials & CASSCF-derived CAS/2h0p magnetic response and spin partition\\
ORCA embedded & anion, total-ion boundary potentials, point-charge field & DCD-CAS(2) and NEVPT2 pairs, nested shell path\\
\bottomrule
\end{tabular}
\end{table}

\begin{table}[htbp]
\centering
\caption{\textbf{Cage input coordinates (\AA).} Ir is at $(0,0,0)$ and $C_3$ is along $z$. Each listed F position has its inversion partner. Li uses measured coordinates; Cs uses the internally relaxed cage at the measured cell. Digits specify inputs, not structural precision.}
\label{tab:coords}
\begin{tabular}{lrrr}\toprule
cage & $x$ & $y$ & $z$\\\midrule
Li & 0.89157970 & 1.24093212 & 1.08599220\\
Li & -1.52046859 & 0.15166461 & 1.08599220\\
Li & 0.62888889 & -1.39259673 & 1.08599220\\
Cs & 1.50098541 & -0.35404088 & -1.11998678\\
Cs & 1.05710110 & 1.12287105 & 1.11998678\\
Cs & 0.44388431 & -1.47691193 & 1.11998678\\\bottomrule
\end{tabular}
\end{table}
The Li and Cs bond lengths are approximately 1.8746 and 1.905957~\AA, with acute angles of $54.5978^\circ$ and $54.0114^\circ$ to the threefold axis. The Li formal-charge field has RMS and maximum gauge-removed residuals of 0.030808 and 0.237163~mV over 672 points on seven spheres. This checks numerical representation of the chosen field rather than polarization of a frozen environment.

\FloatBarrier
\section*{Supplementary Note 2. Finite-space Hamiltonians and numerical checks}
In a common orthonormal spin-orbital basis the finite-space operator is
\begin{equation}
H=E_{\rm core}+\sum_{pq}h_{pq}a_p^\dagger a_q+
\frac12\sum_{pqrs}(pq|rs)a_p^\dagger a_r^\dagger a_s a_q+H_{\rm SOC}.
\label{eq:old_finite_hamiltonian}
\end{equation}
The scalar one-electron terms contain the declared relativistic and embedding operators, and $E_{\rm core}$ is the inactive/core constant. Completeness refers to the chosen orbital groups and allowed occupancies; it does not imply completeness of the orbital basis or all correlation channels.

\textbf{Spaces.} The complete CAS (210 determinants in the four-electron, five-orbital shell), 2h0p (12\,180) and 2h2p (629\,055) spaces keep every spin sector. The occupied group is built from the 18 occupied F~2p orbitals: in a L\"owdin-orthogonalized basis we diagonalize the projected Ir~5$d$ weight and keep the five leading corresponding orbitals. The gap between the fifth and sixth eigenvalues is 0.227 at Li/VQZP, and the space lies within $0.23^\circ$ of an AVAS space\cite{Sayfutyarova2017} built from Ir~5$d$ atomic natural orbitals. Particle orbitals are the first correlating Ir~5$d$ shell.

\begin{table}[htbp]
\centering
\caption{\textbf{Complete finite-space dimensions.} Completeness refers only to the declared orbital groups and occupancy restrictions.}
\label{tab:spaces}
\begin{tabular}{lrr}\toprule
space & active electrons & determinants\\\midrule
metal-shell CAS(4,5) & 4 & 210\\
five-ligand 2h0p & 14 & 12\,180\\
five-ligand 2h2p & 14 & 629\,055\\
full-F-2p 2h0p & 40 & 141\,582\\\bottomrule
\end{tabular}
\end{table}

\begin{figure}[htbp]
\centering
\includegraphics[width=\textwidth]{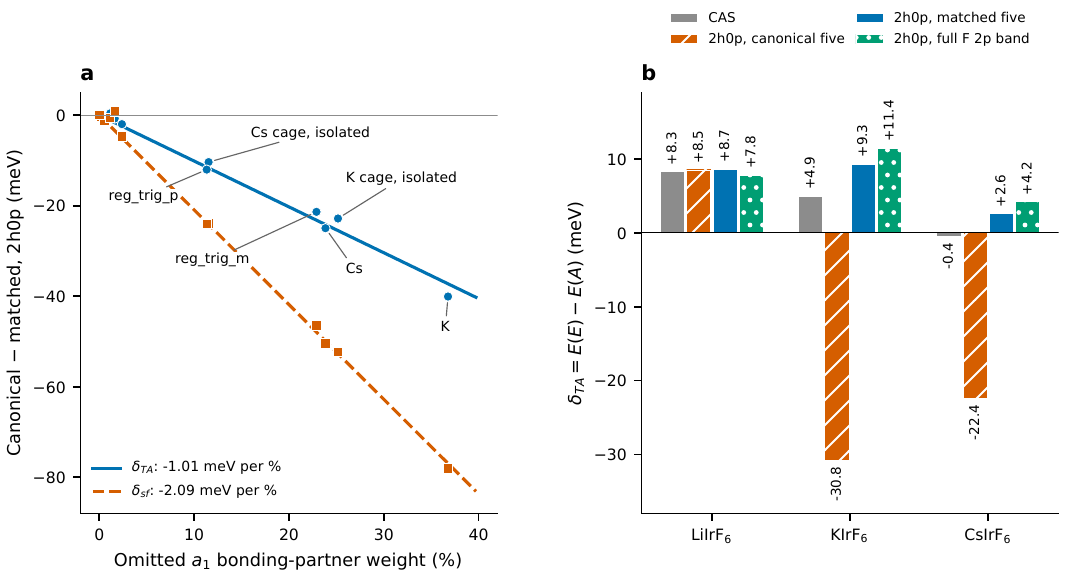}
\caption{\textbf{Occupied-orbital intervention.} Left, changes of spin-free and spin--orbit splittings against omitted bonding-partner weight in 22 retained variants. Right, metal-shell CAS and canonical-five, corresponding-five and full-F-2p occupied-hole spaces. The K and Cs negative splittings do not survive restoration of the corresponding or full occupied groups. Fits summarize the plotted comparisons; they are not universal corrections.}
\label{fig:old_orbital_intervention}
\end{figure}

\textbf{Occupied-orbital intervention.} The corresponding-orbital choice can be tested against canonical selection by individual metal population. In the retained VDZP controls, the diagnosed omitted bonding-partner weights are 36.77\% for K, 23.85\% for Cs and 0.076\% for Li. The canonical five-orbital K/Cs models give $\delta_{TA}=-30.757/-22.415$~meV, whereas corresponding five-orbital spaces give $+9.321/+2.561$~meV and full-F-2p occupied spaces give $+11.422/+4.205$~meV. The sign reversal therefore depends on the anisotropically incomplete occupied subspace. The full-band controls also show that recovery of the sign does not exhaust ligand correlation. Across 22 variants the omitted weight tracks the changes of spin-free and spin--orbit splitting (Supplementary Fig.~\ref{fig:old_orbital_intervention}); this empirical relation describes those selected spaces and is not an orbital-error correction for other materials.

\FloatBarrier

\textbf{Why complete spaces.} Spin--orbit coupling mixes spin-free states across multiplicities. If the spin-free root window used in a state-interaction step cuts through a degenerate group, the E pair splits by an amount set by the window and not by physics; choosing the boundary between complete groups removes that splitting but leaves the energies window-dependent. Solving the spin--orbit problem in the complete finite space avoids both problems for the stated Hamiltonian. Nine independent replays of stored CAS and 2h0p Hamiltonians reproduce the reported barycentres and signed splittings to better than $10^{-5}$~meV, and 488 native spin--orbit levels of a benchmark case are reproduced within 0.003287~meV, with susceptibility agreement within $0.000053\times10^{-6}$~cm$^3$~mol$^{-1}$. Larger 2h2p residuals of 0.12--0.27~meV limit interpretation of smaller differences. These replays check the stated Hamiltonian and operator conventions, not correlation convergence.

\textbf{Assignment.} A and E are identified by the numerical threefold operation and confirmed by the axial spin-transition strength. A legacy routine that sorted levels by energy and took the closest pair as E would assign the sign of $\delta_{TA}$ wrongly whenever A lies above the pair. A deliberately negative control, Cs VDZP in CAS, has A as the third state and $\delta_{TA}<0$ and is recovered correctly by the wavefunction-based assignment.

\textbf{Closure is distinct from state-window convergence.} If $P$ selects spin-free states, $[P,U_g]=0$ is sufficient for the truncated operator $PHP$ to retain a symmetry $[H,U_g]=0$. A boundary that does not cut a degenerate group is a useful practical test, but does not establish completeness of the retained spectrum. Supplementary Table~\ref{tab:old_windows} separates a boundary correction from enlargement of the scalar CI calculation. The 210- and 196-state selections share one scalar CI source; the 307- and 488-state selections share a second source. The larger 826-state calculation reproduces the preceding 488-state subspace within 0.003301~meV before admitting more states.

\begin{table}[htbp]
\centering
\caption{\textbf{Li occupied-hole state-interaction windows.} These historical truncated windows are separate from the complete determinant models used for the final prediction. Roots are quintets/triplets/singlets; $\Delta_1$ and pair defect are in meV and $\chi_{\rm powder}$ is in $10^{-6}$~cm$^3$~mol$^{-1}$.}
\label{tab:old_windows}
\small
\begin{tabular}{lrrrr}
\toprule
window & roots & $\Delta_1$ & pair defect & $\chi_{\rm powder}(0)$\\
\midrule
original, 210 & 5/45/50 & 534.276753 & 0.163502 & 617.804\\
separated boundary, 196 & 3/44/49 & 531.994953 & 0.000514 & 623.163\\
enlarged CI, 307 & 10/59/80 & 530.817181 & 0.000250 & 628.345\\
same CI, 488 & 20/90/118 & 529.690256 & 0.000318 & 637.766\\
larger CI, 826 & 41/140/201 & 530.474734 & 0.000335 & 638.802\\
\bottomrule
\end{tabular}
\end{table}
Removing the original cut reduces the pair defect by a factor of about 318, while moving the first barycentre by $-2.282$~meV and increasing the powder response by 0.867\%. The subsequent 307-to-488 expansion changes the signed physical separation by $-1.205$~meV and the response by $+1.499\%$, despite the already small pair defect. The 488-to-826 changes of these two observables are $+0.0324$~meV and $+0.1625\%$; one small step does not bound states outside the parent. The complete determinant calculation removes the spin-free state-window choice for its declared orbital groups and occupancy restrictions, not the remaining basis, orbital-reference or external-correlation dependence.

\begin{figure}[htbp]
\centering
\includegraphics[width=\textwidth]{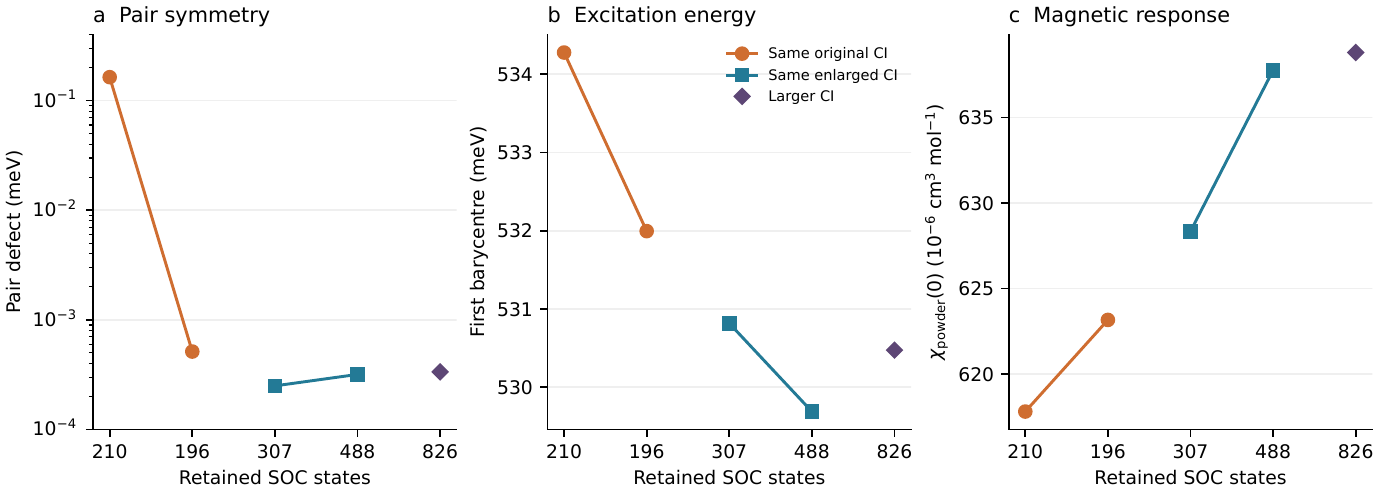}
\caption{\textbf{Boundary closure and state-space completion test different properties.} Pair defect, first barycentre and powder susceptibility for the five Li occupied-hole windows in Supplementary Table~\ref{tab:old_windows}. Orange and blue segments connect selections from a common scalar CI calculation. The independently enlarged 826-state calculation is unconnected. A small pair defect does not certify converged excitation energies or response.}
\label{fig:old_root_completion}
\end{figure}
\FloatBarrier

\FloatBarrier
\section*{Supplementary Note 3. Matched environment tables}
Supplementary Tables~\ref{tab:li} and~\ref{tab:cs} give the matched-pair data behind the environment-comparison figures, including the spin-free single-minus-pair splitting $\delta_\mathrm{sf}$ of the lowest triplet.

\begin{table}[h]
\centering
\caption{\textbf{LiIrF$_6$ matched pairs (meV).} Barycentre $\Delta_1$, spin--orbit $\delta_{TA}$ and spin-free $\delta_\mathrm{sf}$. The VDZP isolated cage uses conventional integrals.}
\label{tab:li}
\small
\begin{tabular}{llrrrrrr}
\toprule
 & & \multicolumn{3}{c}{CAS} & \multicolumn{3}{c}{complete 2h0p}\\
\cmidrule(lr){3-5}\cmidrule(lr){6-8}
basis & model & $\Delta_1$ & $\delta_{TA}$ & $\delta_\mathrm{sf}$ & $\Delta_1$ & $\delta_{TA}$ & $\delta_\mathrm{sf}$\\
\midrule
VDZP & isolated & 543.48 & 3.994 & 4.017 & 527.58 & 4.297 & 4.220\\
VDZP & embedded, 30 F & 550.63 & 11.596 & 19.262 & 534.49 & 12.287 & 20.261\\
VTZP & isolated & 535.22 & 4.147 & 4.372 & 521.46 & 4.446 & 4.574\\
VTZP & embedded, 30 F & 541.15 & 10.844 & 18.041 & 527.17 & 11.469 & 18.895\\
VQZP & isolated & 537.83 & 4.118 & 4.341 & 524.05 & 4.419 & 4.545\\
VQZP & embedded, 30 F & 543.31 & 10.911 & 17.662 & 529.34 & 11.522 & 18.506\\
VQZP & embedded, 72 F & 543.04 & 10.828 & -- & 529.09 & 11.426 & --\\
\bottomrule
\end{tabular}
\end{table}

\begin{table}[h]
\centering
\caption{\textbf{CsIrF$_6$ matched pairs (meV).} Same quantities as Supplementary Table~\ref{tab:li}.}
\label{tab:cs}
\small
\begin{tabular}{llrrrrrr}
\toprule
 & & \multicolumn{3}{c}{CAS} & \multicolumn{3}{c}{complete 2h0p}\\
\cmidrule(lr){3-5}\cmidrule(lr){6-8}
basis & model & $\Delta_1$ & $\delta_{TA}$ & $\delta_\mathrm{sf}$ & $\Delta_1$ & $\delta_{TA}$ & $\delta_\mathrm{sf}$\\
\midrule
VDZP & isolated & 550.98 & 20.069 & 20.520 & 532.30 & 21.731 & 21.590\\
VDZP & embedded & 550.27 & −0.871 & −25.523 & 531.57 & 2.122 & −22.305\\
VTZP & isolated & 542.33 & 20.738 & 22.232 & 525.98 & 22.371 & 23.292\\
VTZP & embedded & 542.43 & 7.740 & −8.231 & 525.99 & 10.015 & −5.960\\
VQZP & isolated & 545.05 & 20.575 & 22.064 & 528.66 & 22.227 & 23.128\\
VQZP & embedded & 546.48 & 6.100 & −9.562 & 529.95 & 8.146 & −7.712\\
\bottomrule
\end{tabular}
\end{table}

\textbf{Independent correlated pairs.} Supplementary Table~\ref{tab:dcd} lists the ORCA calculations along the nested path, at three levels of treatment. The CASSCF splittings already show the opposite environmental responses; dynamic correlation changes their size but not their direction.

\begin{table}[h]
\centering
\caption{\textbf{ORCA nested environment path (meV).} First barycentre and E$-$A separation for CASSCF, DCD-CAS(2) at bias order 0 and order 1.}
\label{tab:dcd}
\small
\begin{tabular}{llrrrrrr}
\toprule
 & & \multicolumn{3}{c}{$\Delta_1$} & \multicolumn{3}{c}{$\delta_{TA}$}\\
\cmidrule(lr){3-5}\cmidrule(lr){6-8}
cage & environment & CASSCF & DCD0 & DCD1 & CASSCF & DCD0 & DCD1\\
\midrule
Li & isolated & 539.5 & 525.3 & 553.9 & 4.21 & 5.18 & 4.76\\
Li & nearest-cation shell & 543.4 & 529.1 & 557.6 & 13.61 & 23.87 & 22.18\\
Li & full embedding & 545.3 & 531.2 & 559.5 & 10.79 & 14.16 & 12.61\\
Cs & isolated & 546.7 & 528.8 & 558.7 & 21.05 & 25.68 & 23.61\\
Cs & nearest-cation shell & 545.8 & 528.2 & 557.6 & 8.12 & 11.35 & 11.75\\
Cs & full embedding & 548.1 & 530.5 & 559.8 & 4.13 & 9.35 & 10.63\\
\bottomrule
\end{tabular}
\end{table}

\textbf{Independent correlation on a common metal-shell reference.} CASSCF, SC-NEVPT2, QD-NEVPT2 and DCD share the recovered RIJK reference within each material, with all 210 CASSCF SOC energies agreeing across branches. The Li orbital-gradient norm is $1.485\times10^{-4}$, below its $2.5\times10^{-4}$ stopping threshold. Supplementary Table~\ref{tab:old_commonref} compares the first barycentre with the defect of the lowest nominal pair. Similar barycentres need not imply similar fine structure.

\begin{table}[htbp]
\centering
\caption{\textbf{Common-reference ORCA correlation controls (meV).} The SC entries are from the QD branch. DCD order 0 is retained as a separate control; order 1 is used for the independent environment comparison.}
\label{tab:old_commonref}
\small
\begin{tabular}{llrrr}
\toprule
material & treatment & $\Delta_1$ & change from CAS & nominal-pair defect\\
\midrule
Li & CASSCF & 545.344084 & 0 & 0.001240\\
Li & SC-NEVPT2 & 566.094492 & +20.750409 & 0.117785\\
Li & QD-NEVPT2 & 559.703107 & +14.359023 & 0.560409\\
Li & DCD order 0 & 531.199218 & -14.144866 & 0.000364\\
Li & DCD order 1 & 559.484228 & +14.140145 & 0.000318\\
Cs & CASSCF & 548.056031 & 0 & 0.001240\\
Cs & SC-NEVPT2 & 566.250299 & +18.194268 & 0.004959\\
Cs & QD-NEVPT2 & 559.392733 & +11.336702 & 0.229371\\
Cs & DCD order 1 & 559.764159 & +11.708128 & 0.000757\\
\bottomrule
\end{tabular}
\end{table}
The separate Li SC-only branch gives 566.094906~meV and a 0.116545~meV pair defect; the corresponding Cs SC-only defect is 0.006199~meV. QD and DCD first barycentres differ by only $+0.219/-0.371$~meV for Li/Cs, while their nominal-pair defects differ substantially. Printed QD effective Hamiltonians reproduce the spectra only to their 0.0304--0.0395~meV printing precision, and transformed QD magnetic operators have not been established here. These controls support separate checks of centroids and fine structure; their increments cannot be subtracted from a different orbital/basis/configuration sequence to isolate a missing correlation channel.
\FloatBarrier

\textbf{Geometry-only response and the restricted weak-field limit.} For isolated cages on the sampled negative-distortion branch, the relation $\delta_{TA}^{\rm pred}=-\kappa\delta_\theta$ with $\kappa=32.60$~meV/degree gives Supplementary Table~\ref{tab:old_geometry} without refitting. Bond lengths differ among these cages. The relation is restricted to that protocol and branch; it is not a universal distortion law or an extrapolation across embedding models.

\begin{table}[htbp]
\centering
\caption{\textbf{Isolated-cage geometry tests.} Extra digits identify the calculations. The last column is calculated/predicted minus one.}
\label{tab:old_geometry}
\begin{tabular}{lrrr}
\toprule
cage & predicted (meV) & DCD (meV) & relative difference\\
\midrule
Na & 3.738229 & 3.832331 & +2.52\%\\
K & 39.828722 & 39.091211 & -1.85\%\\
internally relaxed Li & 2.147308 & 2.208557 & +2.85\%\\
\bottomrule
\end{tabular}
\end{table}
The spin-free singleton-minus-pair splittings along the isolated/nearest-shell/full-embedding path are $+4.488,+19.897,+17.924$~meV for Li and $+22.846,-4.269,-13.586$~meV for Cs. The fourth triplet lies 4.215--4.539~eV above the lowest three, whose pair defects remain below 0.000915~meV. Cs therefore reverses its spin-free order before the outer field is added, while the DCD spin--orbit separation remains positive. Different correlation treatments enter these spin-free and DCD comparisons, so their contrast is not a decomposition into separate crystal-field and SOC energies.

An analytical comparison is available in the 15-dimensional antisymmetric space of two effective-$l=1$ holes. Define the rotationally invariant model
\begin{equation}
H_0=\xi\sum_i\mathbf l_i\cdot\mathbf s_i-2J_H\mathbf S^2-\frac{J_H}{2}\mathbf L^2,
\qquad V_D=D\sum_i(l_{iz}^2-2/3).
\label{eq:old_twohole}
\end{equation}
For an isolated cubic ${}^3P_1$ multiplet, projection of $V_D/D$ gives eigenvalues $(-1/3,1/6,1/6)$ for axial and transverse components. Its spin-free ${}^3P$ singleton-minus-pair separation is $D$, hence
\begin{equation}
\left.\frac{\partial\delta_{TA}}{\partial\delta_{\rm sf}}\right|_{D=0}=\frac12,
\qquad \delta_{TA}=\frac D2+O(D^2/\Delta),
\label{eq:old_weakfield}
\end{equation}
where $\Delta$ separates other field-coupled multiplets. Here $\xi$ is the one-hole SOC coefficient, not its already projected ${}^3P$ value. At $\xi=0.6$~eV, $J_H=0.4$~eV and $D=39.073$~meV, diagonalization gives $\delta_{TA}/D=0.4775142$ with cubic-triplet weight above 0.9976. At $J_H=0$, another multiplet becomes degenerate and this isolated-triplet expansion fails. The result depends on the stated effective space, isotropic SOC and rotationally invariant interaction; a near-unity ratio in an \textit{ab initio} cage is not, by itself, evidence of a missing $e_g$-mediated SOC term.
\FloatBarrier

\textbf{Off-axis single-cation controls.} A single counterion provides a different environment from the threefold-symmetric crystal. At the fixed Li cage geometry, order-1 DCD-CAS(2), CAS(4,5), with the 5/45/50 quintet/triplet/singlet ensemble gives a first-trio span of 4.806~meV for the 132-electron isolated anion, 90.392~meV for the 134-electron neutral Li[IrF$_6$] ion pair and 87.214~meV for an ionic Li$^+$ cap without Li variational functions. These three controls share the archived RIJCOSX protocol. The added Li is at $(2.53074,-1.46112342,-2.27100)$~\AA\ relative to Ir and lies off the threefold axis. Its presence removes the A/E classification, so these numbers are total spans, not signed trigonal splittings. The separate matched RIJK/NR recovery gives 90.432~meV for the neutral ion pair; it involves orbital reoptimization and is not a fixed-orbital integral substitution. Molecular ion-pair calculations relevant to matrix isolation\cite{Lu2024} therefore require their own geometry and symmetry interpretation.

\begin{figure}[h]
\centering
\includegraphics[width=\textwidth]{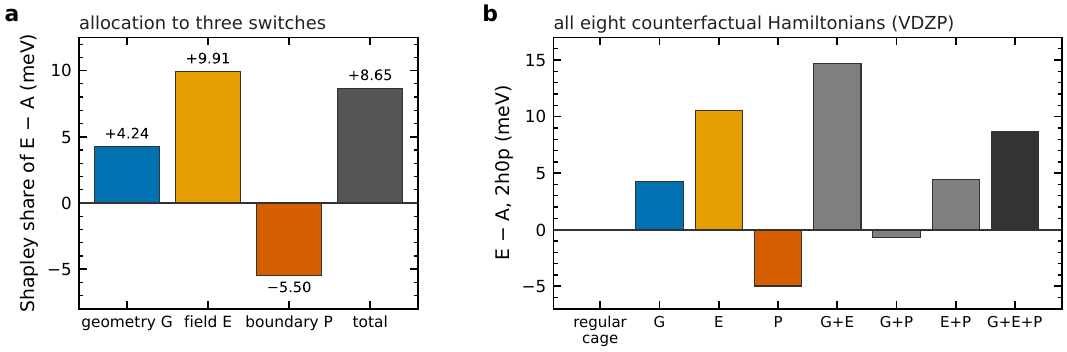}
\caption{\textbf{Factorial environment analysis.} \textbf{a}, Shapley allocation of the 2h0p E$-$A change to geometry, field and boundary, and the total. \textbf{b}, The eight counterfactual Hamiltonians, starting from the regular isolated cage. VDZP, OpenMolcas.}
\label{fig:s1}
\end{figure}

\textbf{Factorial analysis.} In the VDZP Li embedding we switch three ingredients on and off independently: the measured trigonal geometry G (against a regular octahedron with the same mean bond length), the electrostatic field E and the short-range boundary potentials P. The eight resulting Hamiltonians (Supplementary Fig.~\ref{fig:s1}b) give Shapley allocations of +4.24, +9.91 and −5.50~meV, which sum to the total change of 8.65~meV; the largest pairwise interaction, between field and boundary, is −1.08~meV. For a factor $i$ among $N=\{G,E,P\}$, the allocation is
\begin{equation}
\phi_i=\sum_{T\subseteq N\setminus\{i\}}\frac{|T|!(3-|T|-1)!}{3!}
\left[\delta_{TA}(T\cup\{i\})-\delta_{TA}(T)\right].
\label{eq:shapley}
\end{equation}
It averages marginal changes over all six factor orderings and distributes their interactions. The allocation depends on the factor definitions and on orbital relaxation in every member. P is a boundary contrast, not a unique Pauli energy.

\ifdefined\PRLVersion
\begin{figure}[htbp]
\centering
\includegraphics[width=\textwidth]{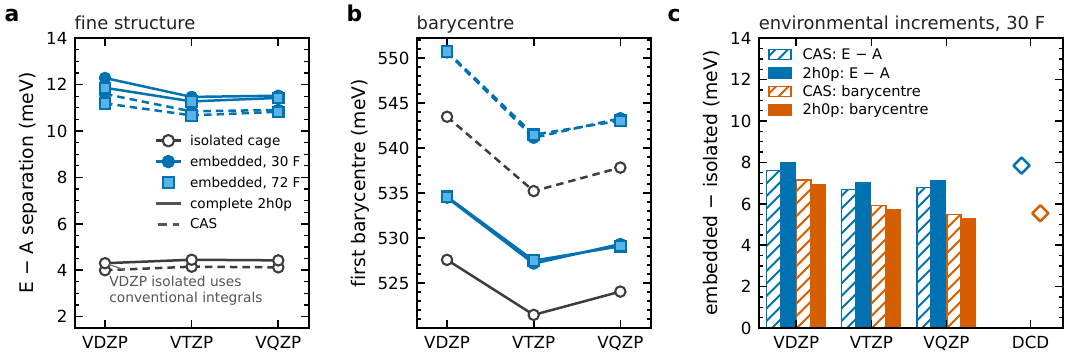}
\caption{\textbf{Matched isolated and embedded LiIrF$_6$ pairs.} (a) E--A separation and (b) first barycentre in CAS (dashed) and complete 2h0p (solid), with occupied boundary functions on 30 or 72 F sites. (c) Embedded-minus-isolated increments. Within each basis group, bars from left to right show CAS splitting (blue hatched), 2h0p splitting (solid blue), CAS barycentre (orange hatched) and 2h0p barycentre (solid orange). Open diamonds at right give the independent order-1 DCD-CAS(2) splitting (blue) and barycentre (orange). The VDZP isolated member uses conventional integrals; VTZP and VQZP pairs share Cholesky integrals. Lines join specified calculations rather than uncertainty intervals.}
\label{fig:matchedsupp}
\end{figure}
\fi

\FloatBarrier
\section*{Supplementary Note 4. Correlation and orbital-reference controls}
\textbf{Configuration sectors.} Supplementary Table~\ref{tab:sec} lists the sector ladder at fixed CASSCF orbitals and VDZP for the three Ir(V) salts, and the ligand-space choices in the robustness figure.

\begin{table}[h]
\centering
\caption{\textbf{Configuration sectors and ligand-space choice (VDZP, meV).} Barycentre and E$-$A for each sector; ``canonical'' and ``corresponding'' refer to the five-orbital occupied group in 2h0p, ``full band'' to the 18-orbital F~2p group.}
\label{tab:sec}
\small
\begin{tabular}{lrrrrrr}
\toprule
 & \multicolumn{2}{c}{LiIrF$_6$} & \multicolumn{2}{c}{KIrF$_6$} & \multicolumn{2}{c}{CsIrF$_6$}\\
\cmidrule(lr){2-3}\cmidrule(lr){4-5}\cmidrule(lr){6-7}
sector & $\Delta_1$ & $\delta_{TA}$ & $\Delta_1$ & $\delta_{TA}$ & $\Delta_1$ & $\delta_{TA}$\\
\midrule
CAS & 548.1 & 8.28 & 548.2 & 4.95 & 549.8 & −0.43\\
0h2p & 542.6 & 8.46 & 541.3 & 5.12 & 542.8 & −0.45\\
2h0p & 532.1 & 8.65 & 529.6 & 9.32 & 531.1 & 2.56\\
1h1p & 546.3 & 9.02 & 545.9 & 10.35 & 547.4 & 2.90\\
2h2p & 523.8 & 9.11 & 520.4 & 9.46 & 521.8 & 2.32\\
\midrule
2h0p, canonical & 532.2 & 8.52 & 529.0 & −30.76 & 530.6 & −22.42\\
2h0p, corresponding & 532.1 & 8.65 & 529.6 & 9.32 & 531.1 & 2.56\\
2h0p, full band & 523.9 & 7.83 & 520.5 & 11.42 & 522.0 & 4.20\\
\bottomrule
\end{tabular}
\end{table}

\textbf{Orbital averaging.} Repeating the Li 2h2p calculation with orbitals averaged over three different ensembles (the lowest three triplets, all 45 triplets, all 50 singlets) leaves the barycentre within a 3.8~meV spread; in CAS the same ensembles spread it by 29.4~meV. The ensemble therefore matters for the energy scale of small spaces and much less once holes and particles are allowed.

\begin{table}[htbp]
\centering
\caption{\textbf{Orbital-ensemble dependence in the Li VDZP model (meV).} The 0.245~meV splitting range is comparable with the saved larger-space residuals.}
\label{tab:ensembles}
\begin{tabular}{lrrr}\toprule
orbital average & CAS $\Delta_1$ & 2h2p $\Delta_1$ & 2h2p $\delta_{TA}$\\\midrule
lowest three triplets & 564.819 & 519.968 & 8.941\\
all 45 triplets & 548.140 & 523.814 & 9.108\\
all 50 singlets & 535.441 & 522.703 & 9.186\\\bottomrule
\end{tabular}
\end{table}

\textbf{Integer-hole PBE0 reference.} Supplementary Table~\ref{tab:pbe0} gives the configuration ladder on orbitals taken from an integer-hole PBE0 density at fixed basis, geometry and embedding, for LiIrF$_6$ and for the $d^5$ salt K$_2$IrF$_6$. The Li barycentre rises by +40.5~meV from CAS to 2h0p, whereas on CASSCF orbitals it falls by 16.1~meV. The principal angles between the two references are at most 8.1$^\circ$ for the metal-like space, 7.8$^\circ$ for the selected ligand space and 2.4$^\circ$ for their union. The E pair on PBE0 orbitals keeps a defect of 0.08~meV, so we report its centroid.

\begin{table}[h]
\centering
\caption{\textbf{Configuration ladder on integer-hole PBE0 orbitals (VDZP, meV).}}
\label{tab:pbe0}
\small
\begin{tabular}{lrrrr}
\toprule
sector & Li $\Delta_1$ & Li $\delta_{TA}$ & Li pair defect & K$_2$IrF$_6$ $\Delta_1$\\
\midrule
CAS & 437.5 & 9.64 & 0.149 & 816.9\\
1h0p & 500.1 & 12.02 & 0.072 & 910.9\\
2h0p & 478.0 & 12.02 & 0.083 & 890.7\\
1h1p & 550.6 & 11.61 & 0.139 & 969.8\\
2h1p & 526.9 & 11.90 & 0.138 & 953.4\\
2h2p & 522.5 & 11.95 & 0.140 & 938.8\\
\bottomrule
\end{tabular}
\end{table}

\begin{table}[htbp]
\centering
\caption{\textbf{Matched orbital-reference comparison in the enlarged Li VDZP embedding (meV).} Geometry, scalar basis and embedding are retained between references. These CASSCF values differ from the VDZP configuration series in Supplementary Table~\ref{tab:sec}.}
\label{tab:matchedorbs}
\begin{tabular}{lrrr}\toprule
reference & CAS $\Delta_1$ & 2h0p $\Delta_1$ & change\\\midrule
CASSCF & 550.629669 & 534.488886 & -16.140784\\
integer-hole PBE0 & 437.510305 & 478.018547 & +40.508242\\\bottomrule
\end{tabular}
\end{table}
The matched 2h0p splittings are 12.286878 and 12.018313~meV. The reference switch changes their barycentres by 56.470338~meV and their splitting by 0.268565~meV. Within the AO overlap metric, the largest principal angles are about $8.1^\circ$ for metal, $7.8^\circ$ for selected ligands and $2.4^\circ$ for their union. The small union angle does not make the partitioned many-electron spaces identical.

\textbf{Dynamic correlation and state averaging.} On the recovered Li reference DCD-CAS(2) raises the CASSCF barycentre from 545.3 to 559.5~meV. Restricting the orbital average to the lowest three triplets while keeping all 210 components in the spin--orbit step raises the DCD barycentre by +10.9~meV for Li and +11.8~meV for Cs. These shifts are comparable to the whole cation dependence of the barycentre in the VDZP DCD series, which is why we do not use the barycentre to rank the salts.

\FloatBarrier
\section*{Supplementary Note 5. Basis and boundary series}
\begin{table}[h]
\centering
\caption{\textbf{Embedded LiIrF$_6$, complete 2h0p (meV).} Splitting and barycentre for the three boundary models through the basis sequence, and the extended-contraction control at VQZP.}
\label{tab:bc}
\small
\begin{tabular}{lrrrrrr}
\toprule
 & \multicolumn{2}{c}{30 F, minimal Li} & \multicolumn{2}{c}{30 F, balanced Li} & \multicolumn{2}{c}{72 F, minimal Li}\\
\cmidrule(lr){2-3}\cmidrule(lr){4-5}\cmidrule(lr){6-7}
basis & $\delta_{TA}$ & $\Delta_1$ & $\delta_{TA}$ & $\Delta_1$ & $\delta_{TA}$ & $\Delta_1$\\
\midrule
VDZP & 12.287 & 534.49 & 14.510 & 538.16 & 11.865 & 534.60\\
VTZP & 11.469 & 527.17 & 11.930 & 527.65 & 11.277 & 527.50\\
VQZP & 11.522 & 529.34 & 11.963 & 530.35 & 11.426 & 529.09\\
extended & 11.282 & 535.43 & -- & -- & -- & --\\
\bottomrule
\end{tabular}
\end{table}
The splitting changes by at most 0.15~meV in the last basis step of any series, while the barycentre moves by up to 6.1~meV between the standard and extended VQZP contractions. The difference in sensitivity mirrors the main result: environmental and basis effects on the excitation energy are larger and less systematic than those on its fine structure.

\FloatBarrier
\section*{Supplementary Note 6. Symmetry, magnetic response and electronic thermodynamics}
The threefold action used for assignment is tested on the one- and two-electron tensors before use. Within each low-energy eigenspace the trivial character labels A and the conjugate pair labels E; time reversal relates the two members of the pair in this even-electron, nonmagnetic problem. The magnetic transition strengths of main text are shown in Supplementary Fig.~\ref{fig:s2}b.

The susceptibility uses the Kubo expression given in Methods with all eigenstates of the finite space, including higher multiplets through a Sternheimer solve, and an explicit bound on omitted thermal populations. Supplementary Fig.~\ref{fig:s2}a shows that both models vary only weakly up to 500~K, as expected for a singlet ground state with a 0.5~eV excitation. At 1~K the matched CAS model gives $\chi_\parallel=553.5$ and $\chi_\perp=536.1$, the matched 2h0p model 651.1 and 630.5 ($10^{-6}$~cm$^3$~mol$^{-1}$, powder 637.3). The electronic heat capacity of the 2h0p model is \ensuremath{1.2\times10^{−5}} at 300~K and 0.017~J~mol$^{-1}$~K$^{-1}$ at 500~K. Core diamagnetism, defects and exchange are not included, and no LiIrF$_6$ susceptibility data are available for comparison. The model used here is the 132-electron CASSCF-derived VDZP reference (family A below), with a splitting of 8.65~meV, smaller than the largest-basis values of the main text.

\begin{figure}[h]
\centering
\includegraphics[width=\textwidth]{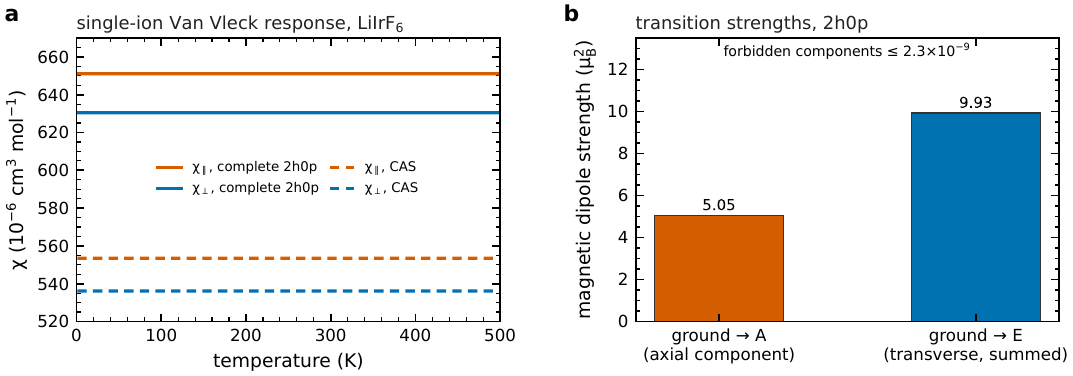}
\caption{\textbf{Local magnetic response of embedded LiIrF$_6$.} \textbf{a}, Parallel and perpendicular single-ion susceptibility of the matched CAS (dashed) and complete 2h0p (solid) models. \textbf{b}, Magnetic dipole strengths from the ground state to the axial state and to the transverse pair in 2h0p.}
\label{fig:s2}
\end{figure}

\begin{table}[htbp]
\centering
\caption{\textbf{Virtual-state contributions to the matched Li 2h0p susceptibility.} Units are $10^{-6}$~cm$^3$~mol$^{-1}$. The representative VDZP Hamiltonian has $(\Delta_1,\delta_{TA})=(532.145582,8.653487)$~meV.}
\label{tab:vv}
\begin{tabular}{lrrr}\toprule
contribution & parallel & transverse mean & powder\\\midrule
first excited trio & 620.8437 & 599.9194 & 606.8942\\
higher virtual states & 30.2542 & 30.5348 & 30.4413\\
complete response, 1 K & 651.0979 & 630.4542 & 637.3354\\\bottomrule
\end{tabular}
\end{table}
Higher states contribute about 4.8\% of the powder response without appreciable thermal population. This response Hamiltonian is distinct from the large-basis 2h0p sequence used for the 11.3--12.0~meV interval.

\begin{figure}[htbp]
\centering
\includegraphics[width=\textwidth]{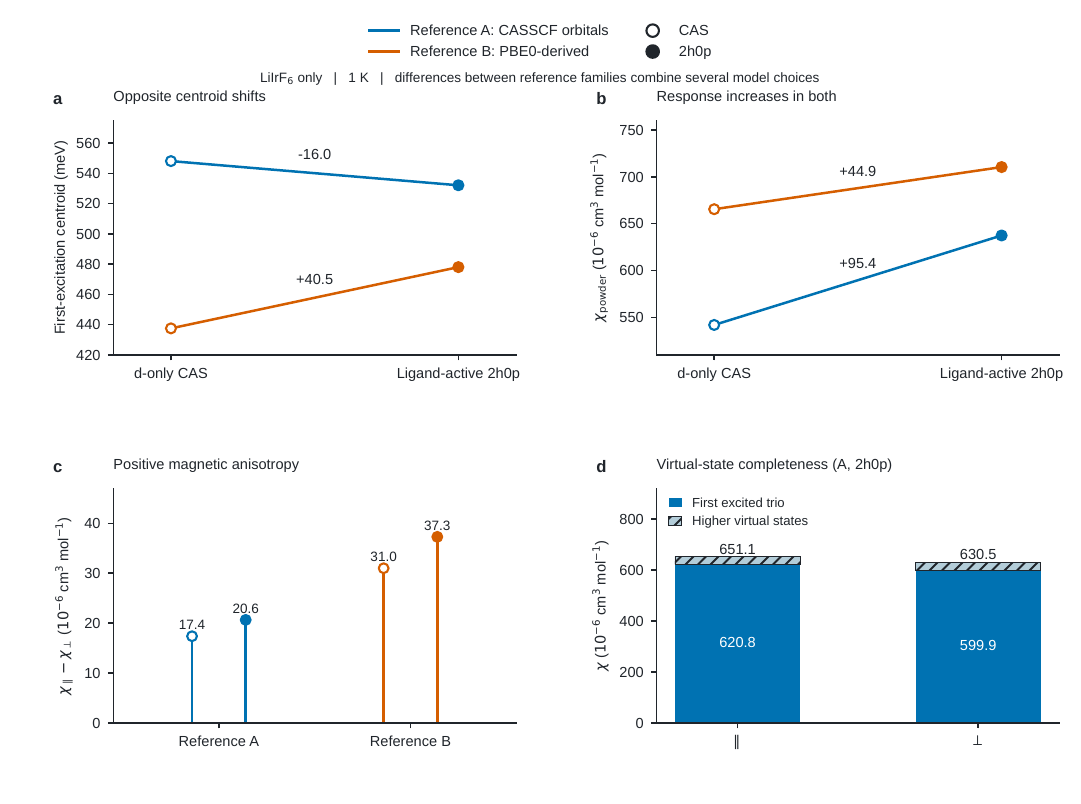}
\caption{\textbf{Reference-family dependence of the local response.} The four panels compare the first barycentre, powder susceptibility, axial anisotropy and first-trio/higher-virtual-state decomposition. A is the 132-electron CASSCF-derived model; B is the 144-electron PBE0-derived model. Open/filled markers denote CAS/2h0p within each family. Higher states contribute virtually despite negligible low-temperature population. The A-to-B comparison is not a convergence sequence or a change of orbitals alone.}
\label{fig:fourresponse}
\end{figure}

\textbf{Four response models.} Supplementary Table~\ref{tab:fourresponse} and Fig.~\ref{fig:fourresponse} compare CAS and complete 2h0p within two orbital-reference families. Family A is the CASSCF-derived VDZP model with 132 explicit electrons and coreless Li boundary potentials. Family B is the integer-hole PBE0-derived model with 144 explicit electrons and the enlarged Li/F boundary. Thus A-to-B differences combine orbital, basis and boundary choices; they are not the matched orbital-only intervention in Supplementary Table~\ref{tab:matchedorbs}. CAS-to-2h0p comparisons within each family retain that family's orbitals and boundary. The two families give opposite changes of the first barycentre, but both give an increased powder susceptibility.

\begin{table}[htbp]
\centering\small
\caption{\textbf{Four Li finite-model responses at 1 K.} Susceptibilities are in $10^{-6}$~cm$^3$~mol$^{-1}$, with $\chi_\perp=(\chi_{xx}+\chi_{yy})/2$ and $\chi_{\rm powder}=\operatorname{Tr}\chi/3$.}
\label{tab:fourresponse}
\begin{tabular}{lrrrr}\toprule
family / space & $\Delta_1$ (meV) & $\chi_\parallel$ & $\chi_\perp$ & $\chi_{\rm powder}$\\\midrule
A / CAS & 548.140 & 553.48 & 536.11 & 541.90\\
A / 2h0p & 532.146 & 651.10 & 630.45 & 637.34\\
B / CAS & 437.510 & 686.02 & 655.02 & 665.35\\
B / 2h0p & 478.019 & 735.16 & 697.87 & 710.30\\\bottomrule
\end{tabular}
\end{table}

\FloatBarrier

\textbf{Finite fields and electronic thermodynamics.} With consistent spin and orbital magnetic operators, the field-dependent Hamiltonian and thermal moment are
\begin{equation}
H(\mathbf B)=H(0)-\boldsymbol\mu\cdot\mathbf B,\qquad
\langle\mu_\alpha\rangle_{T,\mathbf B}=k_BT\frac{\partial\ln Z(\mathbf B)}{\partial B_\alpha},\qquad
Z(\mathbf B)=\sum_n e^{-\beta E_n(\mathbf B)}.
\label{eq:finitefield}
\end{equation}
The derivative is taken at fixed temperature; each eigenstate contributes once. Moments are reported per cluster in $\mu_B$. Independent $\pm0.5$~T checks test the zero-field susceptibility convention, and $\pm5$~T checks at 500~K test its thermal extension. The archived field scan uses $0,\pm5,\pm10,20$~T and remains nearly linear through the tested range. No orbital diamagnetic $B^2$ term or core diamagnetism is added.

For each fixed electronic Hamiltonian, the internal energy, entropy and electronic heat capacity follow
\begin{equation}
U=\langle E\rangle,\qquad
S=R\bigl(\ln Z+\beta\langle E\rangle\bigr),\qquad
C_{\rm el}=R\beta^2\bigl(\langle E^2\rangle-\langle E\rangle^2\bigr),
\label{eq:electronicthermo}
\end{equation}
where the energies are per electronic model and $\beta=(k_BT)^{-1}$. The electronic heat capacity of A/2h0p is $1.23\times10^{-5}$, 0.0165 and 1.259~J~mol$^{-1}$~K$^{-1}$ at 300, 500 and 900~K. It is not a prediction of the total crystal heat capacity.

The extended records evaluate 41 temperatures, $1,2,5,10,20,25,50,\ldots,900$~K, from stored zero- and finite-field spectra. They do not extrapolate the 500~K values. All 210 CAS states are used. The 2h0p thermal window is controlled by its saved eigenpairs, with complementary Sternheimer solves for higher virtual states; five additional thermally relevant states per 2h0p model were checked for the 900~K extension. The largest recorded omitted-response bound is $3.35\times10^{-12}$ in units of $10^{-6}$~cm$^3$~mol$^{-1}$ and the omitted partition weight is below $10^{-18}$. These bounds concern the specified finite Hamiltonians, not missing orbital correlation, lattice expansion or structural stability.

\begin{figure}[htbp]
\centering
\includegraphics[width=\textwidth]{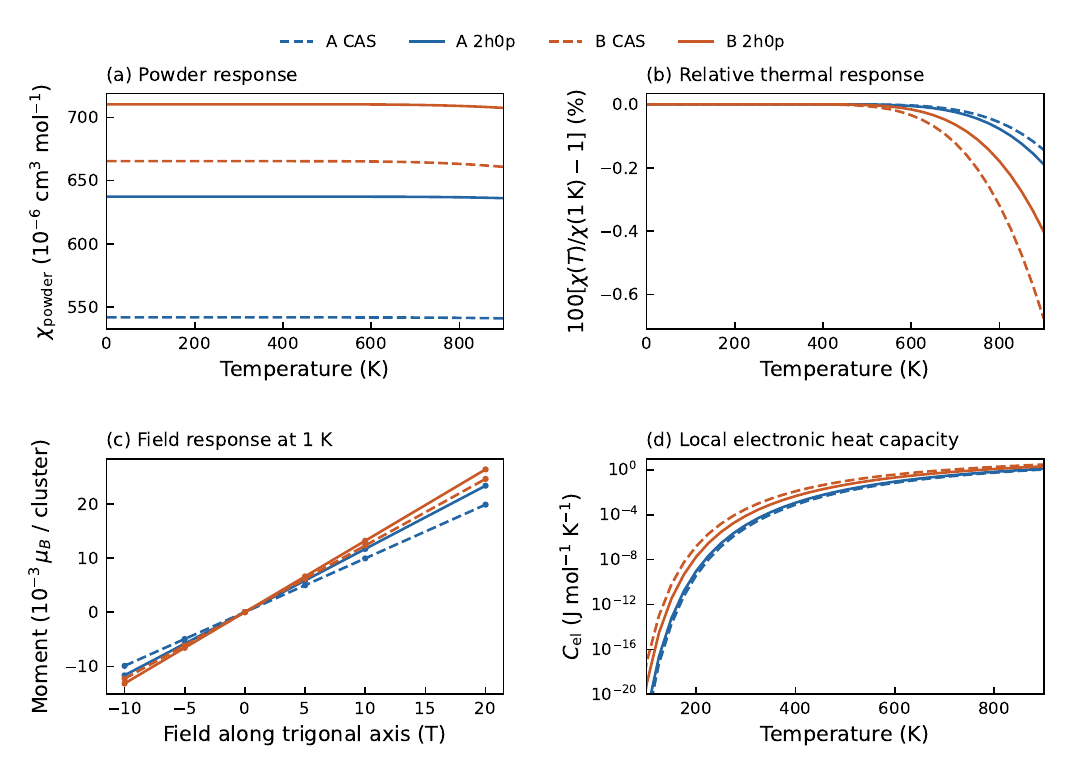}
\caption{\textbf{Temperature and finite-field response of four Li models.} A and B are the 132- and 144-electron families in Supplementary Table~\ref{tab:fourresponse}; dashed/solid lines denote CAS/2h0p. Panels show powder susceptibility, its fractional temperature change, the parallel-field moment at 1~K, and electronic heat capacity. Temperature curves join independently evaluated points. The field response in panel (c) is parallel to $C_3$. The heat capacity excludes phonons, intersite order and structural changes; extending a fixed Hamiltonian to 900~K does not establish crystal stability.}
\label{fig:thermoextended}
\end{figure}
\FloatBarrier

The finite-field temperature scan in Supplementary Fig.~\ref{fig:fieldtemperature} distinguishes the moment at a specified field from the zero-field susceptibility. The transverse finite-field calculation uses the $x$ direction, whereas $\chi_\perp$ in Supplementary Table~\ref{tab:fourresponse} averages $x$ and $y$. Weak temperature variation is consistent with a large local excitation energy and does not predict the absence of collective ordering in the crystal.

\begin{figure}[htbp]
\centering
\includegraphics[width=\textwidth]{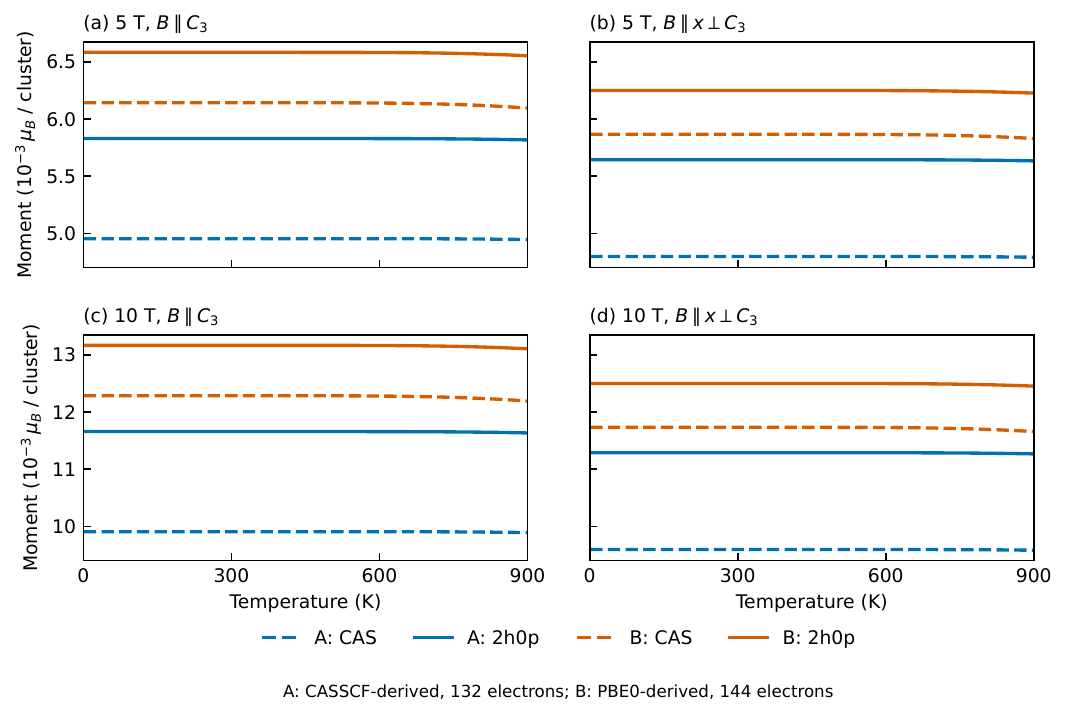}
\caption{\textbf{Local electronic magnetization versus temperature.} Rows show 5 and 10~T; columns show fields parallel to the trigonal axis and along the perpendicular $x$ axis. Each curve contains 41 temperatures evaluated from its finite-field spectrum. Blue/orange denotes family A/B and dashed/solid denotes CAS/2h0p. Model definitions are those of Supplementary Table~\ref{tab:fourresponse}. These local responses omit a bulk exchange Hamiltonian, defects, lattice expansion and phase transitions.}
\label{fig:fieldtemperature}
\end{figure}
\FloatBarrier

\textbf{Atom-resolved spin response.} For A/2h0p, the field-induced spin response can be partitioned in the native AO metric. With angular momenta in units of $\hbar$, define
\begin{equation}
D^{S_a}_{\mu\nu}=\frac{\rho^{S_a}_{\mu\nu}(+B)-\rho^{S_a}_{\mu\nu}(-B)}{2B},\qquad
\frac{\partial m^{\rm spin}_{A,a}}{\partial B}\simeq-g_e\mu_B\operatorname{Re}
\sum_{\mu\in A,\nu}D^{S_a}_{\mu\nu}S_{\nu\mu}.
\label{eq:spinpartition}
\end{equation}
Here $S$ is the AO overlap, $a$ is a spin component, and $B=5$~T. Summing over represented atoms recovers the native whole-cluster spin response. Longitudinal totals are $7.8860\times10^{-4}$ and $7.6409\times10^{-4}$~$\mu_B$~T$^{-1}$ for fields parallel and perpendicular to $C_3$. Ir carries about 87\% of this Mulliken partition and the six fluorides carry the balance. The partition depends on the AO representation and measures spin only; it is neither a real-space isodensity nor the orbital-plus-spin magnetization density. It also does not represent a spontaneous ordered moment.

\begin{figure}[htbp]
\centering
\includegraphics[width=\textwidth]{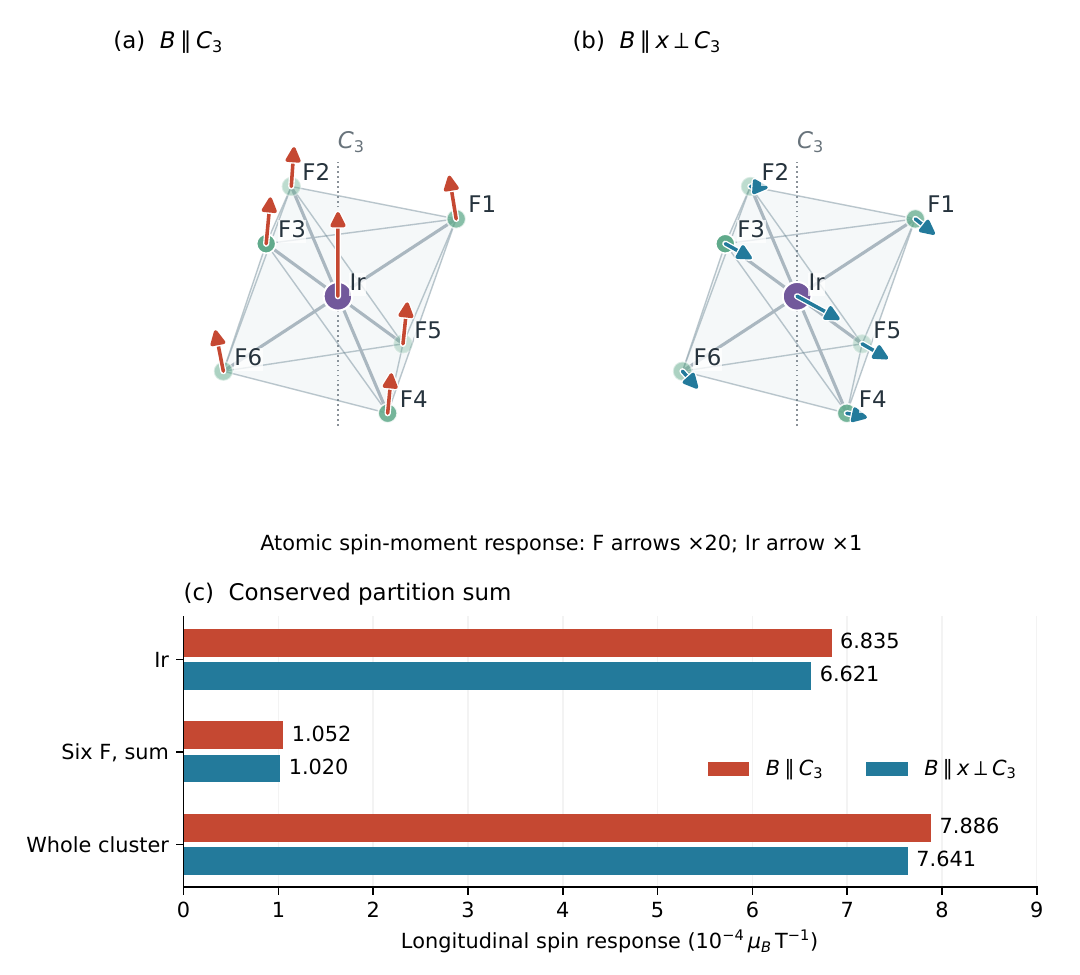}
\caption{\textbf{Field-induced spin response in the 132-electron model.} Translucent faces outline the IrF$_6$ coordination octahedron. Arrows show the native-AO Mulliken partition of the ground-state central difference between $+5$ and $-5$~T for fields parallel and perpendicular to $C_3$. F arrows are enlarged by twenty relative to Ir; directions follow the calculated spin response. Panel (c) uses actual longitudinal magnitudes, which sum to the whole-cluster spin response. Coreless Li boundary potentials carry no variational basis and are omitted. These basis-dependent spin partitions are distinct from the total magnetic response and from bulk order.}
\label{fig:spinpartition}
\end{figure}
\FloatBarrier

The corresponding AO-metric active charge differences integrate to less than $10^{-12}$ electron. Losses from the defined ligand subspaces are 0.0489503 and 0.0833109 electron for families A and B, respectively. These are orbital-subspace populations, not unique atomic charges. The response and density diagnostics therefore distinguish ligand participation in a specified model from a measured charge-transfer or magnetic-order parameter.

\textbf{Historical susceptibility and background identifiability.} The published KIrF$_6$ and CsIrF$_6$ powder data\cite{Earnshaw1961} concern different compounds from LiIrF$_6$. Their own complete-CAS210 responses were compared at the published temperatures. Descriptive fits of the form $\chi(T)=\chi_{\rm electronic}(T)+b+C/T$ give $b=+100.789$ and $+122.688$ in units of $10^{-6}$~cm$^3$~mol$^{-1}$, with RMS residuals 8.515 and 3.129 in the same units. The Curie--Weiss temperature is fixed to zero in these quoted fits. A constant Van Vleck contribution and $b$ enter through identical constant columns, so this fit cannot identify them separately. The source's absolute/background convention and pointwise uncertainties do not support a new magnetic calibration of LiIrF$_6$; the positive offsets also cannot be assigned solely to negative core diamagnetism.

\FloatBarrier
\section*{Supplementary Note 7. Scattering calculation and simulated detection}
\textbf{Operator.} The fast-collision vector channel transforms as $(\boldsymbol\epsilon'^*\times\boldsymbol\epsilon)\cdot\mathbf T^{(1)}$ with a dipole-derived effective vector\cite{Ament2011,Kim2017,vanVeenendaal2006}; $\mathbf T^{(1)}$ is not the magnetic moment. We construct $D^\dagger_{\epsilon'}P_{2p_{3/2}}D_\epsilon$ from each model's own dipole integrals and eigenvectors, up to a common resonance factor, and sum over both outgoing polarizations.

\textbf{Centroid under convolution.} Neglecting the numerical E-pair defect, $\overline E^{(g)}=f_A^{(g)}E_A+[1-f_A^{(g)}]\bar E_E$. Subtracting the two geometries gives the main-text first-moment relation. For a normalized kernel $K$ with zero first moment and a background-subtracted intensity $I$, direct interchange of the integrals gives
\begin{equation}
\frac{\int E(K*I)(E)\,dE}{\int (K*I)(E)\,dE}
=\frac{\int E I(E)\,dE}{\int I(E)\,dE}.
\label{eq:moment}
\end{equation}
The integrals cover the full line. The maximum and the finite-window Gaussian centre are different estimators and are tested numerically below.

\textbf{Own-reference contrasts.} Supplementary Table~\ref{tab:rixs} gives the contrast between the axial shares in the two geometries for all eight models.

\begin{table}[h]
\centering
\caption{\textbf{Orientation contrast and simulated shifts.} Contrast is the difference of A shares between $C_3\parallel\mathbf k_\mathrm{out}$ and $C_3\parallel\mathbf k_\mathrm{in}$. The shift range covers the native-level simulations of all eight models.}
\label{tab:rixs}
\small
\begin{tabular}{lrr}
\toprule
reference & CAS & 2h0p\\
\midrule
30 F, VDZP & 0.99838 & 0.99902\\
72 F, VDZP & 0.99847 & 0.99908\\
integer-hole PBE0, VDZP & 0.99882 & 0.99909\\
balanced Li, VTZP & 0.99852 & 0.99909\\
\midrule
fitted shift (meV) & \multicolumn{2}{c}{9.56--12.30}\\
significance ($\sigma$ per acquisition) & \multicolumn{2}{c}{8.28--10.58}\\
\bottomrule
\end{tabular}
\end{table}

\textbf{Intermediate states.} An atomic Kramers--Heisenberg calculation with explicit $2p_{3/2}$ intermediate states, combining CAS amplitudes with correlated energies, gives an A fraction of 0.921--0.9995 for $C_3\parallel\mathbf k_\mathrm{out}$ across the tested core-hole lifetimes and multiplet parameters. This is a sensitivity check of the fast-collision result, not a correlated intermediate-state calculation. The nominal A fractions in the A- and E-preferential geometries are 0.9958 and 0.000451. The large-linewidth control agrees with its corresponding fast-collision calculation to $3.2\times10^{-11}$ relatively. Only the A-preferential geometry received the full parameter grid listed in Methods.

\textbf{Simulated detection.} Each orientation is simulated 2000 times with 1000 counts, a background of 10\% of the peak, 25~meV Gaussian resolution and a 1~meV calibration uncertainty. A single Gaussian plus constant is fitted in a fixed window. The reported uncertainty is that of one acquisition; the Monte Carlo standard error of the mean shift is two orders of magnitude smaller. All 96,000 fits converged.

\textbf{Vibrations.} A cage-vibronic model of the isolated cage, $T_1\otimes(e_g+t_{2g})$ with couplings from finite differences, reduced the effective A--E splitting without reversing it. Its reduction factors are about 0.71--0.77 across the coupling-derivative choices. That model does not contain the vibrational potential of the embedded crystal, so its reduction factor is not applied to the fixed-nuclei prediction. The explicit Hamiltonian, operator normalization and parameter tuples are given in Methods. The distinction between a static level and a vibronic RIXS peak also arises in cubic $d^5$ hexahalides\cite{Iwahara2023}, which do not directly validate this $d^4$ Li model.

\begin{table}[htbp]
\centering
\caption{\textbf{Cage-vibronic sensitivity parameters (meV).} The coupling convention is $q_j=a_j+a_j^\dagger$; its zero-point scale is included in $g_e,g_t$. Neither model is a vibrational potential matched to the final embedded electronic reference.}
\label{tab:vibparams}
\begin{tabular}{lrrrr}\toprule
coupling-derivative model & $\hbar\omega_e$ & $\hbar\omega_t$ & $g_e$ & $g_t$\\\midrule
first & 75.1474 & 32.5344 & 29.5121 & 12.2445\\
second & 76.0404 & 31.9509 & 29.0794 & 13.3197\\\bottomrule
\end{tabular}
\end{table}

\textbf{Coupling-extraction sensitivity.} The isolated-cage calculation permits a direct comparison of positive-side, central and negative-side finite differences. Its $e_g$ slopes are $-175.398456$, $-198.701610$ and $-222.004764$~meV per $\sqrt{\mathrm{amu}}$~\AA, in that order; the corresponding $t_{2g}$ slopes are $+52.077859$, $+51.624929$ and $+51.171999$. The original parameters used positive-side derivatives; central and negative-side extractions are sensitivity controls. The independently evaluated sensitivity cases are retained in Supplementary Table~\ref{tab:old_vibderivatives}.

\begin{table}[htbp]
\centering
\caption{\textbf{Derivative-extraction sensitivity in the isolated-cage vibronic model.} Separations and barycentre changes are in meV. These are protocol variations, not a statistical error interval or a correction applied to the final embedded material.}
\label{tab:old_vibderivatives}
\begin{tabular}{lrrr}
\toprule
derivative & zero-phonon separation & reduction factor & barycentre change\\
\midrule
positive side & 6.68868 & 0.77299 & -19.36441\\
central & 6.42512 & 0.74253 & -21.84209\\
negative side & 6.12428 & 0.70776 & -24.70486\\
\bottomrule
\end{tabular}
\end{table}
The coupling-extraction spread exceeds the retained oscillator-basis residual. A symmetric half-step and modes matched to the final embedded electronic reference would be needed for a material correction. Cubic symmetry permits a $Q_{xy}Q_{yz}Q_{zx}$ invariant, so an odd finite-displacement contribution is not by itself a symmetry violation. Coincident E sticks are summed before normalization. The phonon-vacuum calculation is a low-temperature model; a 32~meV oscillator has a mean occupation of about 0.41 at 300~K.
\FloatBarrier

\FloatBarrier
\section*{Supplementary Note 8. Periodic reference and $GW$ controls}
\textbf{Bands and magnetism.} Nonmagnetic PBE+SOC on the measured structure gives a Kohn--Sham gap of 0.418~eV on the sampled mesh. In a doubled 16-atom cell an antiferromagnetic PBE+SOC solution lies 34.33~meV per formula unit below the matched nonmagnetic state, with Kohn--Sham gaps of 0.397 and 0.421~eV. Other spin configurations and the role of correlation were not explored, so no bulk phase is assigned.

\textbf{$GW$.} WEST $G_0W_0$@PBE+SOC on a $4^3$ mesh, with up to 256 dielectric eigenvectors, produces multiple Dyson solutions near a strong self-energy pole\cite{Veril2018,Monino2022}. The fitted pole scale is about 0.86~eV. The finest tested 3.125~meV regulator gives a selected-root separation of 1.16410945~eV; these digits identify that calculation, not a material-gap accuracy.

\begin{figure}[h]
\centering
\includegraphics[width=\textwidth]{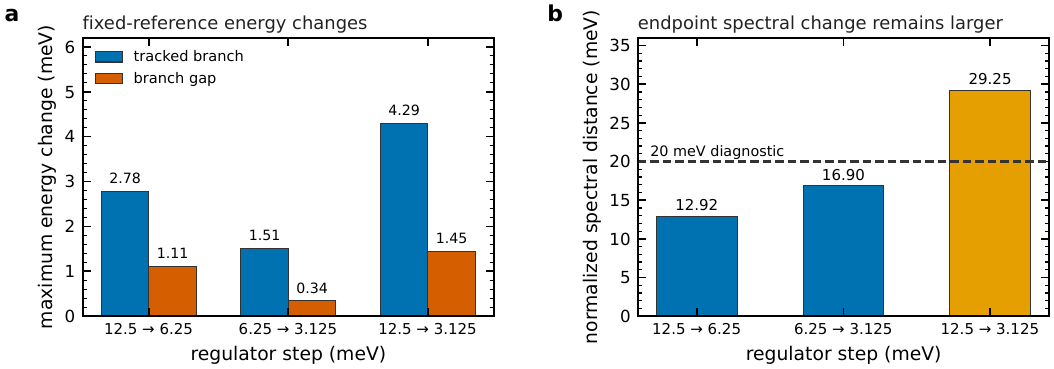}
\caption{\textbf{Corrected-code, fine-grid $GW$ regulator controls.} \textbf{a}, Maximum changes of tracked branch energies and branch-gap combinations. \textbf{b}, Maximum normalized 1-Wasserstein spectral distance over 128 band-62/63 curves at 64 $k$ points. The dashed line is the 20~meV diagnostic threshold: both successive halvings fall below it, whereas the full endpoint comparison does not. The values do not establish a physical branch assignment or a zero-regulator limit.}
\label{fig:s3}
\end{figure}

Supplementary Fig.~\ref{fig:s3} and Supplementary Table~\ref{tab:gwcontrols} use the corrected-code, fine-output-grid regulator sequence. The contour treatment includes the finite-$k$ equality half-residue repair, and all three comparisons use 12801 output points over 0--8~eV. The normalized spectral transport compares 128 tracked band-62/63 curves over 64 $k$ points. Successive regulator halvings give maximum distances of 12.9154 and 16.8994~meV, but the endpoint comparison gives 29.2477~meV. These replace the coarse-grid implementation diagnostics and do not support extrapolation to zero regulator.

\begin{table}[htbp]
\centering
\caption{\textbf{Independent regulator controls at fixed electronic reference.} Maxima are over the stated tracked branch and normalized spectral controls. Changed root counts refer to 128 sampled curves.}
\label{tab:gwcontrols}
\small
\begin{tabular}{lrrrr}\toprule
regulator step & branch shift & gap shift & spectral distance & changed counts\\
(meV) & (meV) & (meV) & (meV) & /128\\\midrule
12.5 to 6.25 & 2.7794 & 1.1087 & 12.9154 & 6\\
6.25 to 3.125 & 1.5136 & 0.3401 & 16.8994 & 11\\
12.5 to 3.125 & 4.2930 & 1.4488 & 29.2477 & 5\\\bottomrule
\end{tabular}
\end{table}
The endpoint spectral change exceeds 20~meV and root counts change. Screening-rank shifts of about 60--71~meV, global-edge identification, starting-point dependence and physical branch assignment remain unresolved. Neither a sequence of small branch increments nor linear regulator scaling supplies a converged charge gap. No rigid $GW$ shift is applied to the cluster excitations.

\textbf{Charge partitions and coordination topology.} We retain the core-augmented density partition to support the charge-analysis method reported in the main text. Neutral-atom core tables define the basin reference, and the separately loaded valence density is integrated in the basins, using valence nuclear charges 17, 3 and 7 for Ir, Li and F. This is an approximate core-restored reference. The native $72^3$ density is Fourier-interpolated to the denser integration grids in Supplementary Table~\ref{tab:chargegrid}; the sequence tests basin integration for one density.

\begin{table}[htbp]
\centering\small
\caption{\textbf{Integration-grid sensitivity of the density partitions.} Bader charges and the largest absolute Bader--critic2 difference, in units of the elementary charge. The F column is the mean over six sites.}
\label{tab:chargegrid}
\begin{tabular}{rrrrr}\toprule
grid & Ir & Li & F & maximum method difference\\\midrule
$72^3$ & 2.163998 & 0.922536 & -0.514376 & 0.030016\\
$108^3$ & 2.182766 & 0.923294 & -0.517630 & 0.017384\\
$144^3$ & 2.194456 & 0.923141 & -0.519553 & 0.008400\\
$216^3$ & 2.201246 & 0.923024 & -0.520665 & 0.004087\\\bottomrule
\end{tabular}
\end{table}

The final Ir-plus-six-F charge is approximately $-0.923e$, balancing Li within the $0.00028e$ integration residual. The last refinement changes the Ir charge by $0.00679e$; equivalent F populations agree within $0.000006e$. These quantities describe the specified density partition and do not redefine formal Ir(V) or measure ligand-hole configuration weight. Six Ir--F bond critical points on 1.8746~\AA\ contacts have density approximately $0.1804~e\,a_0^{-3}$; six Li--F contacts at 2.0348~\AA\ have approximately $0.01715~e\,a_0^{-3}$. The Laplacian magnitudes vary under resampling and are not used to infer bond energies or purely ionic bonding. All grids have the expected zero Morse sum, a consistency condition rather than a completeness proof.

\FloatBarrier
\section*{Supplementary Note 9. Conditional intersite-exciton model}
The retained two-site calculation uses eight electrons in twelve spin orbitals ($495$ determinants), with Wannier-derived hopping, $U=3$~eV and $J_H=0.4$~eV. Projection onto the sixteen products of local singlet/trio states follows the intersite-model approach of ref.~\citenum{Pajskr2016}. Local terms are subtracted before assembling the connected bond contributions. For the 21 retained bonds, the minimum selected-state weight is 0.999445 and the minimum projection-Gram eigenvalue is 0.999295; the zero-hopping residual is below $5\times10^{-14}$~eV.

\begin{figure}[htbp]
\centering
\includegraphics[width=.88\textwidth]{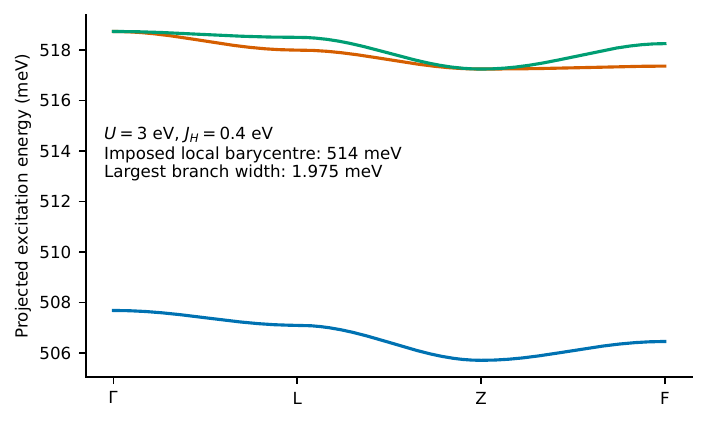}
\caption{\textbf{Projected intersite dispersion in the archived ambient model.} The three branches use $U=3$~eV, $J_H=0.4$~eV and the imposed 514/11~meV local barycentre/splitting. The largest sampled branch width is 1.975~meV. The plot describes this projected model, rather than a dispersion calculated from the final complete-2h0p cluster states.}
\label{fig:intersite}
\end{figure}

The phenomenological local matching imposes a 514~meV barycentre and 11~meV splitting. Its three projected branch widths are 1.97476, 1.48814 and 1.48832~meV (Supplementary Fig.~\ref{fig:intersite}). The branch envelope also contains the imposed local splitting, so its total width is not a propagation bandwidth. A separate coherent calculation takes the local energies from the same Wannier--Kanamori Hamiltonian as the exchange: 342.486927, 360.756199 and 360.768994~meV, with the finite pair defect retained. These local states are not identified with the multireference cluster eigenvectors by substituting their energies alone.

\FloatBarrier

Let $\epsilon$ contain the local excitation energies, $u$ the on-site quadratic shift, and $h_R$ and $p_R$ the normal hopping and pair-creation blocks for bond $R$, all in energy units. The Hermitian quadratic Nambu energy Hessian obeys the all-wavevector operator bound
\begin{equation}
\lambda_{\min}M(\mathbf q)\geq
\lambda_{\min}(\epsilon+u)-2\sum_R\|h_R\|_2-2\sum_R\|p_R\|_2.
\label{eq:nambubound}
\end{equation}
Here $\|\cdot\|_2$ is the operator norm. The two norm contributions are 3.043205 and 4.575246~meV. The resulting lower bounds are 499.183976~meV for the phenomenological matching and 335.004236~meV for the coherent native Hamiltonian. The respective sampled minimum bosonic frequencies, 505.713457 and 341.533426~meV, are distinct from these Hessian bounds.

A small nonzero linear source remains; the quadratic uniform displacement is bounded by $1.52\times10^{-4}$ and $2.27\times10^{-4}$, respectively. Positive curvature excludes continuous harmonic softening in these Hamiltonians. It does not settle first-order or multi-exciton transitions, the interaction tensor, or the material ground state. A faithful projection of the final cluster states would require their charge-changing transition amplitudes and a common orbital gauge. The unrelaxed compression and pumping scans in the older archive are outside the claims of this paper.

\clearpage
\section*{Supplementary Note 10. Operator provenance and excitation energies}
All excitation energies below are measured from the ground state of the same operator: $\epsilon_i=E_i-E_0$. The first-manifold barycentre is $\Delta_1=(\epsilon_A+\epsilon_{E,1}+\epsilon_{E,2})/3$, the signed separation is $s=(\epsilon_{E,1}+\epsilon_{E,2})/2-\epsilon_A$, and the pair defect is $d_E=|\epsilon_{E,2}-\epsilon_{E,1}|$ when the state assignments are justified. Thus $\Delta_1=(E_A+E_{E,1}+E_{E,2})/3-E_0$ for total eigenvalues; no further ground-state subtraction is applied to tabulated excitation energies.

\begin{table}[htbp]
\centering
\small
\caption{\textbf{Distinct LiIrF$_6$ operators used in the two studies.} Energies in meV. Values marked imposed are model inputs; the other values are calculated. A closest-pair defect in a raw spectrum is not a symmetry-assigned A--E separation.}
\label{tab:operatorprovenance}
\begin{tabular}{p{0.37\linewidth}rrp{0.28\linewidth}}
\toprule
operator & $\Delta_1$ & $s$ & status and reference\\
\midrule
embedded VQZP 2h0p & 529.337 & 11.522 & principal finite-space cluster\\
isolated VQZP 2h0p & 524.052 & 4.419 & matched isolated cluster\\
native Wannier--Kanamori & 354.671 & 18.276 & local spectrum of the intersite model\\
phenomenological local matching & 514 & 11 & imposed local spectrum\\
ligand-active MS-CASPT2, raw & 460.591 & --- & closest-pair defect 11.990\\
same MS operator, $C_3$-projected & 456.040 & 13.66 & diagnostic at zero reference rotation\\
\bottomrule
\end{tabular}
\end{table}

The isolated and embedded VQZP pairs use the measured Li cage, DKH2/ANO-RCC integrals and the 45-triplet CASSCF(4,5) orbital average. The embedded model has 144 explicit electrons including six Li$^+$ cores; the isolated anion has 132. The 2h0p sector correlates fourteen electrons in the five selected occupied ligand combinations and five metal orbitals, allowing up to two ligand holes. SOC acts in the complete declared determinant space. Threefold symmetry identifies states; these rows are not obtained by projecting a perturbative spectrum. The embedding, orbital selection and full spaces are specified in the crystal-control study.

The separate Wannier--Kanamori model uses $U=3$~eV, $J_H=0.4$~eV and eight electrons in twelve spin orbitals for its two-site parent (495 determinants). Its local SOC and crystal-field terms come from the Wannier Hamiltonian; it has neither the cluster boundary nor its multireference correlation treatment. The imposed 514/11~meV variant replaces the local spectrum while retaining the projected bond terms. Neither variant is a correction to the VQZP cluster energies.

The MS rows use the embedded 144-electron Li reference, ANO-RCC-VDZP, a ligand-active CAS(14,10), IPEA 0.25 and a 0.1~Hartree imaginary shift. The 33-singlet/32-triplet/15-quintet state window and AMFI SOC treatment are identical before and after projection. Projection changes the operator, so the raw centroid must not be paired with the projected splitting. The root-resolved native inputs and representations are retained in the multiplet-validation archive. These rows describe calculated operators, not measured spectra.
\FloatBarrier

The cluster and intersite constructions are detailed in Supplementary Notes~1--3 and 9. The MS-CASPT2 comparison belongs to the separate multiplet-validation study\cite{CompanionMultiplets}. Archive file identifiers and hashes for this table are listed in \texttt{MODEL\_PROVENANCE.json}; they identify the stored operators without asserting that the different models have a common physical error.

\FloatBarrier
\bibliographystyle{naturemag}
\bibliography{references}